\PassOptionsToPackage{natbibapa}{apacite}
\documentclass[draft]{agujournal2019}
\let\cite\citet
\usepackage{amsmath,amssymb}
\usepackage{array,booktabs,multirow}
\usepackage{url} 
\usepackage{lineno}
\usepackage[inline]{trackchanges} 
\usepackage{soul}
\usepackage{graphicx}

\usepackage[final,colorlinks=true,
            linkcolor=blue,
            citecolor=blue,
            urlcolor=blue]{hyperref}

\newcommand {\Ra}{\mathrm{Ra}}
\newcommand {\Ek}{\mathrm{Ek}}
\newcommand {\Nus}{\mathrm{Nu}}
\newcommand {\Ri}{\mathrm{Ri}}

\draftfalse

\journalname{JGR: Planets}

\makeatletter
\AtBeginDocument{\NAT@longnamesfalse}
\makeatother

\begin{document}
\raggedbottom

\title{Competition between slantwise convection and baroclinic eddies in icy moon oceans: the role of ice shell thickness gradients}

\authors{Yaoxuan Zeng\affil{1} and Malte F. Jansen\affil{1}}

\affiliation{1}{Department of the Geophysical Sciences, The University of Chicago, Chicago, IL 60637, USA}

\correspondingauthor{Yaoxuan Zeng. Present address: Department of Earth, Atmospheric and Planetary Sciences, Massachusetts Institute of Technology, Cambridge, MA 02139, USA}{yxzeng@mit.edu}


\begin{keypoints}
\item Competition between slantwise convection and baroclinic eddies in ocean heat transport is studied under icy-moon-relevant conditions
\item Ocean heat transport smooths ice shell topography if baroclinic eddies dominate but favors poleward-thinning ice if convection dominates
\item Ocean heat transport alone is unlikely to maintain the present-day ice shell topography on Enceladus and Titan
\end{keypoints}

\begin{abstract}

Observing icy moon oceans is challenging because they are hidden beneath thick ice shells. Previous modeling studies of ocean circulation have focused on two major processes: slantwise convection driven by bottom heating and baroclinic eddies driven by surface buoyancy gradients. These processes can transport heat in opposite meridional directions, affecting ice freezing and melting and hence ice shell geometry. Ice shell thickness variations in turn drive ocean circulation by generating surface buoyancy gradients through the pressure dependence of the freezing point. Therefore, observations of ice shell geometry may help constrain ocean dynamics. Here, we investigate which process dominates ocean heat transport, and discuss the implications for ice shell geometry. When the meridional ice shell thickness gradient is large or bottom heating is weak, baroclinic eddies dominate meridional heat transport and tend to reduce the thickness contrast; when the gradient is small or heating is strong, slantwise convection dominates and favors thinner polar ice. We derive a scaling law for the critical equator-to-pole ice shell thickness contrast, and test it using global numerical simulations. For Enceladus and Titan, we predict that baroclinic eddies dominate ocean heat transport, suggesting that ocean heat transport alone is unlikely to maintain their inferred present-day ice shell geometry. For Europa and Ganymede, where ice thickness contrasts remain poorly constrained, we predict critical contrasts of order 10~m and several meters, respectively. Larger contrasts would be reduced by ocean heat transport unless sustained by other processes, such as tidal dissipation within the ice shell.

\end{abstract}

\section*{Plain Language Summary}

On icy moons, two major processes govern ocean heat transport: slantwise convection driven by seafloor heating and baroclinic eddies generated by surface density differences. These processes can transport heat in opposite directions, influencing where ice freezes or melts and hence ice shell geometry. Ice shell thickness variations, in turn, change the freezing point through pressure differences, generating surface density gradients that drive ocean circulation. Ice shell geometry may therefore reveal the circulation of these hidden oceans. Using theory and global ocean simulations, we find that when the ice thickness contrast is large or seafloor heating is weak, baroclinic eddies dominate and tend to reduce ice thickness contrasts. When the contrast is small or heating is strong, slantwise convection dominates and transports heat toward the poles, favoring thinner polar ice. Enceladus and Titan are likely in the former regime, so ocean heat transport alone is unlikely to maintain their thinner polar ice. For Europa and Ganymede, the actual thickness contrasts remain uncertain. We estimate transition thresholds of about ten meters on Europa and several meters on Ganymede. Larger contrasts would be reduced by ocean heat transport unless sustained by other processes, such as tidal dissipation within the ice shell.

\section{Introduction}\label{sec:intro}

Over the past few decades, the Galileo and Cassini missions have revealed the existence of subsurface oceans in several icy moons that orbit giant planets \citep{khurana1998induced,neubauer1998sub,zimmer2000subsurface,kivelson2002permanent,iess2012tides,mckinnon2015effect,thomas2016enceladus}. On Enceladus and Europa, the ocean is thought to be in contact with rocky interiors, where water-rock interactions may provide chemical energy for microbial life \citep{zolotov2001composition,moran2008methyl,mckay2008possible,hsu2015ongoing,sekine2015high,waite2017cassini,weber2023review}. These moons are therefore prime targets in the search for life beyond Earth. However, studying these oceans is challenging because they are hidden beneath thick ice shells, making direct observations infeasible.

Previous modeling studies of icy moon oceans have mainly focused on two major processes governing ocean circulation and heat transport: convection and baroclinic eddies. The first group of studies treats icy moon oceans as rotating convection systems \citep[e.g.,][]{soderlund2019ocean,amit2020cooling,kvorka2022numerical,bire2022exploring,lemasquerier2023europa,cabanes2024zonostrophic,gastine2025rotating,terra2026bottom}, with convection driven by heating from the core and cooling at the ice-ocean interface. Under strong rotational constraints, convection organizes into columnar structures aligned with the planetary rotation axis. Within the tangent cylinder (a virtual cylinder parallel to the rotation axis and tangent to the solid core), convective motions are aligned with the rotation axis, a process known as slantwise convection. Outside the tangent cylinder, convection takes the form of equatorial rolls, with fluid motions circulating around the rotation-aligned columns \citep{ashkenazy2021dynamic,bire2022exploring}.

The second group of studies treats icy moon oceans as baroclinic systems, similar to Earth's atmosphere \citep[e.g.,][]{kang2022different,zhang2024ocean,zhang2026does,kang2026subsurface}. These studies focus on ocean circulation driven by surface buoyancy gradients arising from freezing point variations associated with ice shell thickness gradients, with some also including salinity variations induced by differential freezing and melting. The meridional buoyancy gradient drives baroclinic eddies, which primarily transport buoyancy along isopycnals, i.e., surfaces of constant density. In this framework, the energy sustaining ocean circulation is generally supplied by vertical mixing in a stably stratified ocean driven by tides and librations, while the strength of such mixing remains poorly constrained \citep{jansen2023energetic}. Other modeling studies have considered both bottom heating and buoyancy gradients at the ice-ocean interface \citep[e.g.,][]{kang2022does,zeng2024effect,kang2023modulation,kvorka2024role}. These studies have explored different parameter regimes and predicted substantially different ocean circulation and heat transport patterns. Slantwise convection preferentially transports heat poleward, whereas baroclinic eddies tend to transport heat down the temperature gradient, which is equatorward on Enceladus. A key question is therefore which dynamical regime is most representative of different icy moon oceans and what determines the transition between these regimes.

Addressing this question is essential to understanding the role of ocean heat transport in shaping the ice shell geometry. The evolution of the ice shell thickness is governed by ice flow and by freezing and melting at the ice-ocean interface. The latter are determined by the local heat budget, which depends on spatial patterns of conductive heat loss to space, tidal heating in both the solid core and ice shell, and how ocean circulation redistributes heat \citep{kang2022does}. The dominant ocean heat transport mechanism influences whether it helps maintain or reduce ice shell thickness variations, and observations of these variations may thus provide a window into the underlying ocean dynamics. On Enceladus, Cassini shape, gravity, and libration measurements indicate a non-uniform ice shell \citep{nimmo2011geophysical,iess2014gravity,thomas2016enceladus,tajeddine2017true}. Assuming Airy isostatic compensation, in which the observed long-wavelength topography is compensated by deflections of the ice-ocean interface, these measurements imply a thinner polar shell than the equatorial shell. Representative equator-to-pole thickness contrasts are about 15--25 km \citep{vcadek2016enceladus,beuthe2016ice,hemingway2019enceladus}. On Titan, Cassini gravity and topography measurements indicate strongly compensated long-wavelength topography. If also interpreted as Airy-type compensation, these observations imply shell thickness variations of order 10~km \citep{nimmo2010shell,lefevre2014structure,soderlund2020ice}. Note that the observed surface topography may alternatively be compensated by lateral density variations within the ice shell, i.e., Pratt compensation (cf. \cite{hemingway2019enceladus} for Enceladus and \cite{vcadek2021density} for Titan). In this case, surface topography may not produce a pressure-driven freezing point gradient at the ice-ocean interface. For Europa, observational constraints are weaker. Using Galileo limb profiles and gravity field constraints, \cite{nimmo2007global} inferred an upper bound of approximately 7~km on long-wavelength lateral ice shell thickness variations, assuming Airy isostasy and a conductive ice shell with spatially uniform basal heat flux.

Previous studies have examined the competition between baroclinic eddies and convection using theoretical analyses and numerical simulations of different fluid flows \citep[e.g.,][]{stone1966non,stone_baroclinic_1971,jeffery_effect_2009,callies_baroclinic_2018,kang2023modulation,kvorka2024role,wang2026tug}. In the context of icy moon oceans, \cite{kang2023modulation} investigated how baroclinic eddies and convection affect where bottom heating is delivered to the ice-ocean interface. Baroclinic eddies transport heat upward along isopycnals. In icy moon oceans, water beneath thicker ice tends to be colder and denser. This dense water sinks and fills the deep ocean, creating a stratified layer beneath thinner ice. When isopycnals originating from the ice-ocean interface beneath thinner ice do not reach the seafloor, bottom heating is largely redirected toward regions beneath thicker ice by baroclinic eddies. As bottom heating increases, the isopycnals become steeper and eventually reach the seafloor, allowing some of the bottom heating to reach regions beneath thinner ice. \cite{wang2026tug} further investigated this transition over a broader parameter range using local simulations that better resolve convection.


However, this transition does not necessarily indicate a change in the dominant mechanism of ocean heat transport. Even when isopycnals reach the seafloor, baroclinic eddies may still sustain the required upward buoyancy transport and a stable stratification throughout the ocean, thereby suppressing convection. Here, we examine when the dominant mechanism of ocean heat transport transitions from baroclinic eddies to slantwise convection. We propose that the transition occurs when baroclinic eddies can no longer sustain the upward buoyancy flux supplied by bottom heating, test this prediction using global numerical simulations, and discuss its influence on the ice shell geometry. Section~\ref{sec:theory} presents the theoretical scaling analysis. Section~\ref{sec:simulation} compares theory against the simulation results. Section~\ref{sec:moons} applies our scaling to different icy moons. Section~\ref{sec:comparison} compares our results with previous studies. Section~\ref{sec:discussion} provides discussion. Section~\ref{sec:conclusion} summarizes the main conclusions.

\section{Theoretical prediction}\label{sec:theory}

In this section, we estimate the critical equator-to-pole ice shell thickness contrast separating regimes dominated by slantwise convection and baroclinic eddies. The strength of baroclinic eddies is related to ice shell thickness variations: a non-uniform ice shell produces pressure variations at the ice-ocean interface, which modify the local freezing point and thereby generate a meridional buoyancy gradient that drives baroclinic eddies. Slantwise convection is driven by bottom heating, so its strength depends on the bottom buoyancy flux. We therefore expect slantwise convection to dominate when bottom heating is strong and the meridional buoyancy gradient is weak, and vice versa.

To obtain a more quantitative transition point, we begin with a baroclinic-eddy-dominated regime in which the ocean is stably stratified and baroclinic eddies transport the entire prescribed bottom buoyancy flux to the surface. Buoyancy transport by baroclinic eddies is approximately adiabatic, so that the eddy buoyancy flux is directed along isopycnals. The transport can then be represented by an eddy streamfunction $\psi_e$ \citep{vallis2017atmospheric}:

\begin{equation}\label{eq:BC_ratio}
    B_{r,\mathrm{BC}} = -\psi_e \partial_y b, \qquad B_{y,\mathrm{BC}} = \psi_e \partial_r b,
\end{equation}

\noindent where $b$ is buoyancy, $\partial_y \equiv (1/r)(\partial/\partial\theta)$, $\partial_r \equiv \partial/\partial r$, $r$ is radius, $\theta$ is latitude, and the subscript BC denotes the contribution from baroclinic eddies.

The eddy streamfunction scales as

\begin{equation}\label{eq:kappaBC_VL}
    |\psi_e| \sim V_e D_e,
\end{equation}

\noindent where $V_e$ is the characteristic eddy velocity scale and $D_e$ is the characteristic vertical isopycnal displacement \citep{mcdougall2001temporal}.

In statistical equilibrium, we assume that the energy cascade rate balances the rate of baroclinic energy conversion, estimated from the upward eddy buoyancy flux \citep{held1996scaling}:

\begin{equation}\label{eq:epsilonne}
    |B_{r,\mathrm{BC}}| \sim V_e^3 L_\beta^{-1},
\end{equation}

\noindent where 

\begin{equation}\label{eq:nbeta}
    L_\beta \sim |B_{r,\mathrm{BC}}|^{1/5} \beta^{-3/5}
\end{equation}

\noindent is the characteristic horizontal energy-containing eddy scale constrained by the $\beta$-effect \citep{vallis1993generation}, $\beta \sim 2\Omega/R$ is the meridional gradient of planetary vorticity, $\Omega$ is the planetary rotation rate, and $R$ is the planetary radius. Combining Equations~\ref{eq:epsilonne} and \ref{eq:nbeta} gives

\begin{equation}\label{eq:Ve}
    V_e \sim |B_{r,\rm BC}|^{2/5}\beta^{-1/5}.
\end{equation}

Because baroclinic eddies transport buoyancy approximately adiabatically along isopycnals, their characteristic horizontal and vertical length scales are related by $D_e \sim |s|L_\beta$, where $s \equiv -\partial_y b/\partial_r b$ is the isopycnal slope. Once $|s| L_\beta \gtrsim D$, where $D$ is the ocean depth, the finite depth limits further increase of the vertical isopycnal displacement and hence the vertical buoyancy flux carried by adiabatic baroclinic eddies. The maximum vertical buoyancy flux is therefore expected near $|s| L_\beta \sim D$. Combining Equations~\ref{eq:BC_ratio}, \ref{eq:kappaBC_VL}, and \ref{eq:Ve} and setting $D_e\sim D$ at the maximum, we obtain

\begin{equation}
    B_{r,\mathrm{BC,max}} \sim (D|\partial_y b|)^{5/3} \beta^{-1/3} \quad \mathrm{when} \quad |s| L_\beta \sim D.
\end{equation}

\begin{figure}
    \centering
    \includegraphics[width=1.0\linewidth]{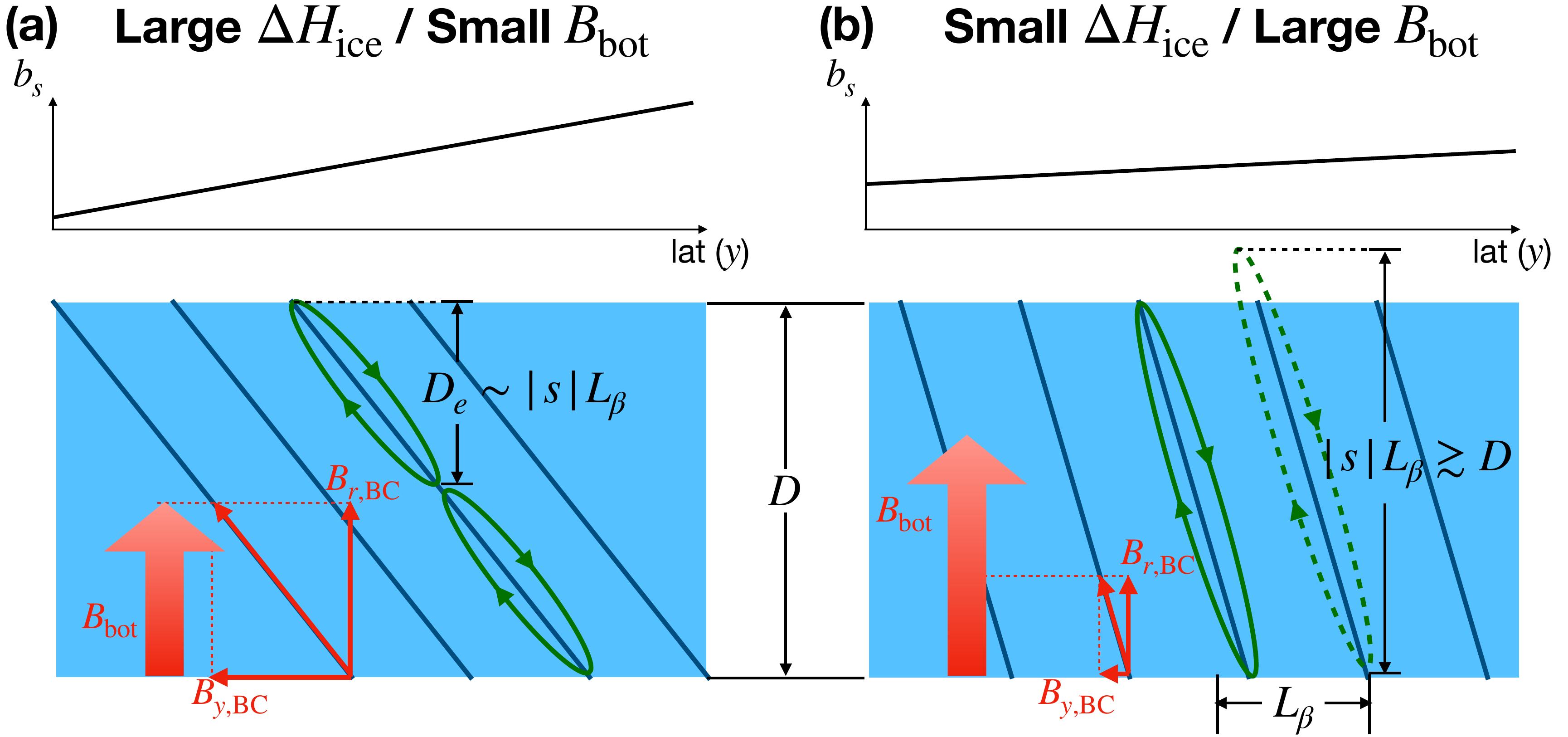}
    \caption{\textbf{Schematic of the regime transition.} Blue lines represent isopycnals, green loops represent schematic baroclinic eddy motions along isopycnals, thin red arrows represent the meridional and vertical components of the baroclinic eddy buoyancy flux, and thick red arrows denote the prescribed bottom buoyancy flux. See text for details.}
    \label{fig:transition_sketch}
\end{figure}

When $B_{r,\mathrm{BC,max}}$ is smaller than the prescribed bottom buoyancy flux $B_{\rm bot}$, baroclinic eddies can no longer carry the required upward buoyancy flux, and slantwise convection must contribute to vertical heat transport (Fig.~\ref{fig:transition_sketch}). Once convection makes a substantial contribution, heat transport can no longer be described by the adiabatic baroclinic-eddy closure. The scaling above therefore does not apply in the slantwise-convection-dominated regime, but it can predict the breakdown of the baroclinic-eddy-dominated regime.

In the baroclinic-eddy-dominated regime, baroclinic eddies carry the entire prescribed bottom buoyancy flux, $B_{r,\mathrm{BC}}=B_{\rm bot}$, and the characteristic vertical isopycnal displacement scales as $D_e \sim |s|L_\beta\sim |s| B_{\rm bot}^{1/5} \beta^{-3/5}$. Substituting these relationships into Equations~\ref{eq:BC_ratio}, \ref{eq:kappaBC_VL}, and \ref{eq:Ve} gives

\begin{equation}\label{eq:s_prefactor}
    |s| \simeq k_s |B_{\rm bot}|^{2/5} \beta^{4/5} |\partial_y b|^{-1}, \quad D_e \simeq k_D|B_{\rm bot}|^{3/5} \beta^{1/5} |\partial_y b|^{-1},
\end{equation}

\noindent where $k_s$ and $k_D$ are undetermined dimensionless prefactors.

\begin{figure}
    \centering
    \includegraphics[width=0.9\linewidth]{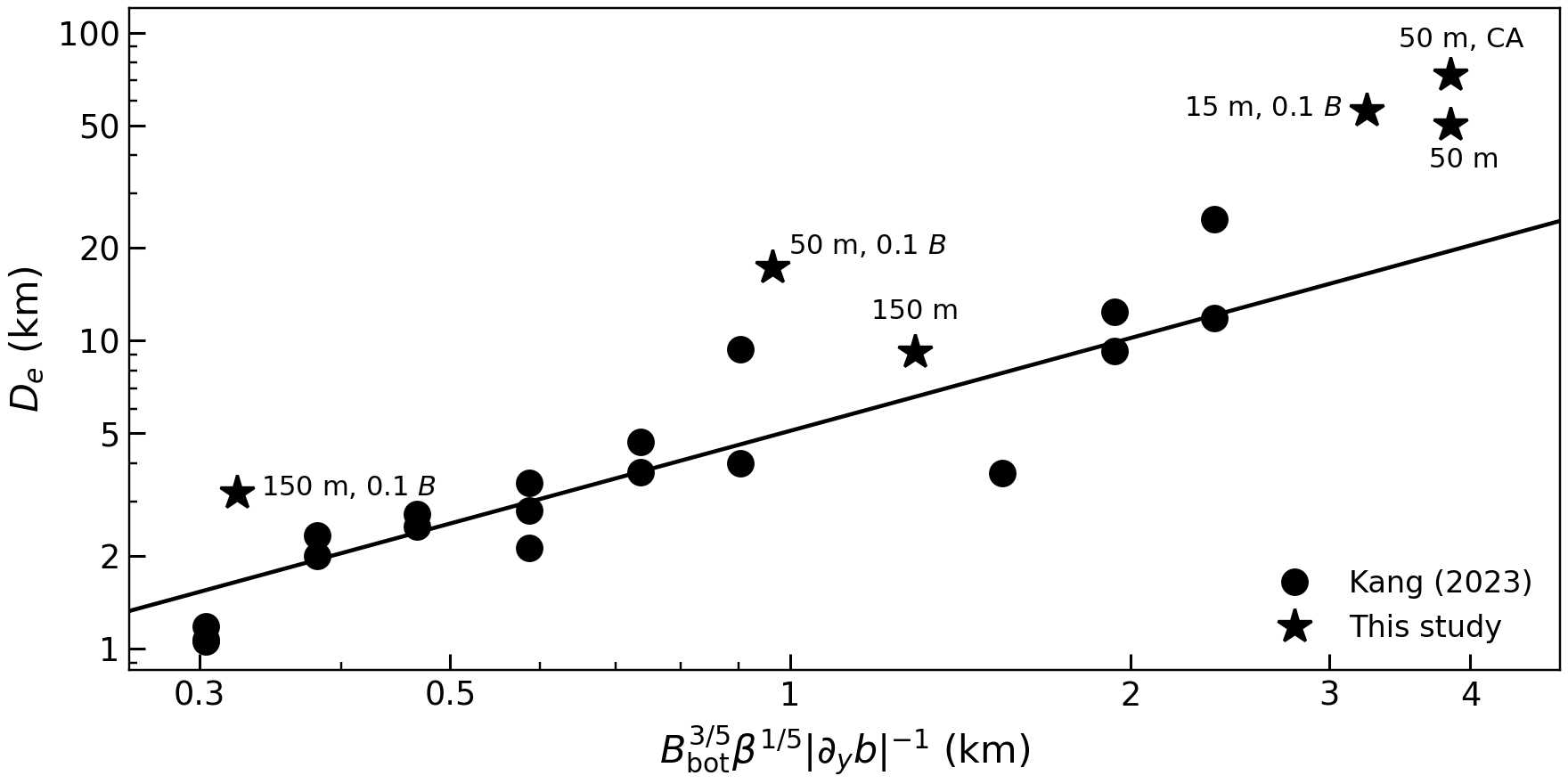}
    \caption{\textbf{Vertical isopycnal displacement.} The horizontal axis shows the scaling $B_{\rm bot}^{3/5} \beta^{1/5} |\partial_y b|^{-1}$, and the vertical axis shows the diagnostic from simulations for the RMS vertical isopycnal displacement, $D_e$. Circles indicate baroclinic-eddy-dominated simulations in \cite{kang2023modulation}, with the black line indicating the prediction with the fitted prefactor, $k_D \approx 5.1$. Stars show the six baroclinic-eddy-dominated simulations in this study, including sensitivity tests. See \ref{app:scale} for the detailed diagnostic method.}
    \label{fig:mixing-length}
\end{figure}

The isopycnal slope $|s|$ increases with stronger bottom heating $B_{\rm bot}$ or a weaker meridional buoyancy gradient $|\partial_y b|$, the latter being controlled by the ice thickness gradient. When bottom heating is weak or the ice thickness gradient is large, the vertical isopycnal displacement is limited by the $\beta$-effect and the isopycnal slope. Baroclinic eddies dominate the heat transport, carrying the imposed bottom heating to the surface (Fig.~\ref{fig:transition_sketch}a). As bottom heating increases or the ice thickness gradient decreases, isopycnals steepen. Once $|s| L_\beta \gtrsim D$, the finite ocean depth limits the vertical isopycnal displacement, and baroclinic eddies can no longer transport all the imposed bottom heating to the surface (Fig.~\ref{fig:transition_sketch}b). Slantwise convection must then contribute to, and eventually dominate, the vertical heat transport.

To determine $k_D$, we diagnose the root-mean-square (RMS) vertical isopycnal displacement in the baroclinic-eddy-dominated simulations of \cite{kang2023modulation}. We obtain $k_D \approx 5.1$ (Fig.~\ref{fig:mixing-length}; see \ref{app:scale} for details). We assume that the peak-to-peak displacement is approximately three times the RMS displacement, so that the transition occurs when $D_e \simeq D/3$. The critical meridional buoyancy gradient is therefore obtained from Equation~\ref{eq:s_prefactor} as

\begin{equation}\label{eq:dyb_c}
    |\partial_y b|_c \simeq 3k_D B_{\rm bot}^{3/5} \beta^{1/5} D^{-1}.
\end{equation}

We next translate the critical meridional buoyancy gradient into a critical equator-to-pole ice shell thickness contrast. We assume that the surface buoyancy contrast $\Delta b_s$ arises entirely from variations in the local freezing point, such that $\Delta b_s = g \alpha_T \Delta T_f$, where $\Delta T_f$ is the equator-to-pole freezing point contrast at the ice-ocean interface. The freezing point contrast is related to the ice shell thickness contrast by

\begin{equation}\label{eq:Tf}
    |\Delta T_f| = k_p |\Delta p| = k_p \rho_i g |\Delta H_{\rm ice}|,
\end{equation}

\noindent where $k_p=7.61\times10^{-8}$~K~Pa$^{-1}$ describes the pressure dependence of the freezing point and $\rho_i=917$~kg~m$^{-3}$ is the ice density. Using $|\partial_y b| \sim \Delta b_s/ (\pi R/2)$ and $\beta \sim 2\Omega /R$, the critical equator-to-pole ice shell thickness contrast is

\begin{equation}\label{eq:HiceScale_buoyancy}
    \Delta H_{\mathrm{ice},c} \simeq \frac{3k_D \pi}{2} B_{\rm bot}^{3/5} k_b^{-1} (2\Omega)^{1/5} R^{4/5} D^{-1},
\end{equation}

\noindent where $k_b \equiv k_p \rho_i \alpha_T g^2$ is the buoyancy contrast per unit ice shell thickness contrast, and $B_{\rm bot} = Q_{\rm bot} g \alpha_T / (\rho_w c_{pw})$ is the bottom buoyancy flux. Here $Q_{\mathrm{bot}}$ is the bottom heat flux, $g$ is gravity, $\alpha_T$ is the thermal expansivity, $\rho_w$ is the reference water density, and $c_{pw}$ is the specific heat capacity of water. To make the dependence of the transition on planetary parameters explicit, we substitute the expressions for $k_b$ and $B_{\rm bot}$ to obtain

\begin{equation}\label{eq:HiceScale}
    \Delta H_{\mathrm{ice},c} \simeq \frac{3k_D \pi}{2} (k_p \rho_i)^{-1} \alpha_T^{-2/5} \left( \frac{Q_{\rm bot}}{\rho_w c_{pw}} \right)^{3/5} (2\Omega)^{1/5} R^{4/5} g^{-7/5} D^{-1}.
\end{equation}

The scaling predicts that baroclinic eddies dominate for ice shell thickness contrasts larger than $\Delta H_{\mathrm{ice},c}$, whereas slantwise convection becomes essential for smaller contrasts. For icy moons with similar bulk densities, gravity scales approximately with radius, $g\propto R$. Equation~\ref{eq:HiceScale} then reduces to

\begin{equation}\label{eq:HiceProp}
    \Delta H_{ice,c} \propto Q_{bot}^{3/5} \alpha_T^{-2/5} (2\Omega)^{1/5} R^{-3/5}D^{-1}.
\end{equation}

Thus, for a fixed ice shell thickness contrast, baroclinic eddies are more likely to dominate on moons with weaker bottom heating, larger thermal expansivity, slower rotation, larger planetary radius, or a deeper ocean. The result that baroclinic eddies are more effective at smoothing ice shell thickness variations on larger, more slowly rotating icy moons is consistent with \cite{kang2022different} (cf. their Equation~31), despite the fact that they considered a different physical setting. They neglect bottom heating, with ocean circulation sustained by vertical diffusion, and focus on the competition between baroclinic eddy heat transport and differential tidal heating in the ice shell, rather than between baroclinic eddy and slantwise convective heat transport as considered here.

\section{Numerical simulations}\label{sec:simulation}

\subsection{Simulation setup}\label{subsec:setup}

\begin{figure}[t]
    \centering
    \includegraphics[width=1.0\linewidth]{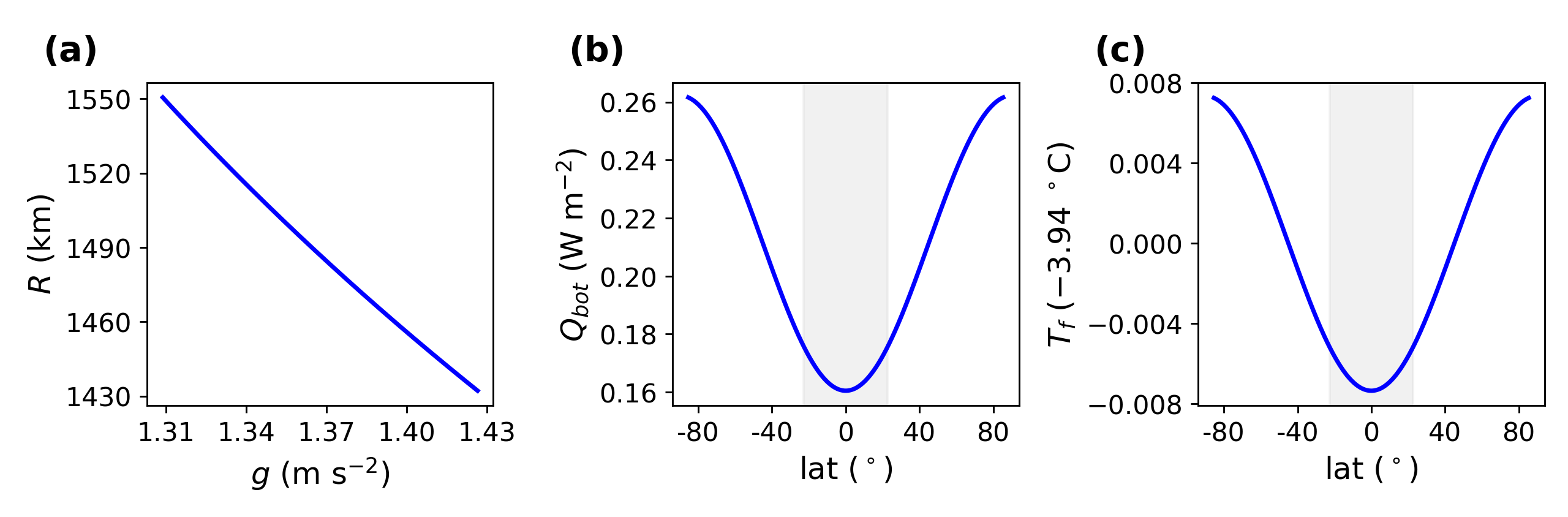}
    \caption{\textbf{Simulation setup.} Panels (a)-(c) show the vertical gravity profile, the bottom heat flux profile, and the surface freezing point (relative to $-3.94$~$^\circ$C), respectively. Panel (c) corresponds to the simulation with $\Delta H_{ice}=150$~m. For other simulations, the amplitude of the freezing point variation is scaled in proportion to $\Delta H_{\rm ice}$. In panels (b) and (c), the gray shading indicates the region outside the tangent cylinder.}
    \label{fig:sim_setup}
\end{figure}

To test the transition scaling in Section~\ref{sec:theory}, we carry out numerical simulations using the Massachusetts Institute of Technology General Circulation Model (MITgcm). We solve the nonhydrostatic equations for a Boussinesq fluid in a 3-D rotating spherical shell, where all sphericity terms and all components of the Coriolis force are retained \citep{adcroft2018mitgcm}. We adopt ocean properties of $\rho_w=1000$~kg~m$^{-3}$, $c_{pw}=4000$~J~kg$^{-1}$~K$^{-1}$, and $\alpha_T = 3 \times 10^{-4}$~K$^{-1}$. The planetary rotation rate is set to $\Omega = 2.1 \times 10^{-5}$~s$^{-1}$. The ocean bottom and surface radii are $r_{\rm bot}=1431$~km and $r_{\rm surf}=1551$~km, respectively, corresponding to an ocean depth of 120~km. Gravity is set to 1.3~m~s$^{-2}$ at the surface, and its depth dependence is included \citep[Fig.~\ref{fig:sim_setup}a; cf. Appendix B in][]{zeng2021ocean}. At the ocean bottom, we prescribe a spatially varying heat flux that peaks at the poles, following the pattern of tidal dissipation \citep{beuthe2013spatial,choblet2017powering}, with a global mean of 0.2~W~m$^{-2}$ (Fig.~\ref{fig:sim_setup}b). These parameters are broadly representative of Europa (Table~\ref{tab:moons}).

Substituting these values into Equation~\ref{eq:HiceScale} yields a critical ice shell thickness contrast of $\Delta H_{ice,c}\approx 25$~m. This corresponds to a very small ice shell slope, whose direct topographic effect on ocean circulation is expected to be negligible. This height variation is also too small to resolve with affordable vertical grid spacing. We therefore employ a flat upper boundary in the ocean model and represent the effect of ice shell thickness variations solely through the prescribed surface freezing point distribution. To investigate the transition from slantwise-convection-dominated to baroclinic-eddy-dominated regimes, we perform simulations with $\Delta H_{ice}=0$, 1.5, 15, 50, and 150~m, corresponding to freezing point contrasts of $\Delta T_f=0$, $1.4\times10^{-4}$, $1.4\times10^{-3}$, $4.7\times10^{-3}$, and $1.4\times10^{-2}$~K, respectively. The surface temperature is restored toward

\begin{equation}
    T_s(\theta)=T_0 - \Delta T_f \left( \cos^2{\theta}- \frac{1}{2} \right),
\end{equation}

\begin{table}[h]
\caption{Icy moon ocean parameters, adapted from Table~1 in \cite{soderlund2019ocean}. See \ref{app:moon_parameter} for details.}
\centering
\setlength{\tabcolsep}{3pt}
\resizebox{\linewidth}{!}{%
\begin{tabular}{c|cccc}
\toprule
Parameter & Enceladus & Titan & Europa & Ganymede \\
\midrule
$R$ (km) & 252 & 2575 & 1561 & 2631 \\
$g$ (m~s$^{-2}$) & 0.1 & 1.4 & 1.3 & 1.4 \\
$2\Omega$ (s$^{-1}$) & $1.1 \times 10^{-4}$ & $9.2 \times 10^{-6}$ & $4.2 \times 10^{-5}$ & $2.0 \times 10^{-5}$ \\
$D$ (km) & 12--63 & 91--420 & 97--131 & 119--518 \\
\midrule
$B_{\rm bot}$ ($10^{-13}$ m$^2$~s$^{-3}$) & 0.0392--2.63 & 3.11--28.7 & 14.6--96.7 & 14.8--156 \\
$R/L_\beta \sim R B_{\rm bot}^{-1/5} \beta^{3/5}$ & $196$--$454$ & $71$--$111$ & $113$--$165$ & $81.3$--$130$ \\
$|s_c| \simeq k_s |B_{\rm bot}|^{2/5} \beta^{4/5} |\partial_y b|_c^{-1}$ & $4.73$--$23.8$ & $1.3$--$3.95$ & $3.05$--$3.52$ & $1.96$--$7.06$ \\
\midrule
$\Delta H_{\rm ice}$ (m) & $1.5\times 10^4$--$2.5 \times 10^4$ & $1\times 10^3$--$1 \times 10^4$ & $<7 \times 10^3$ & / \\
$\Delta H_{{\rm ice},c}$ (m) & $4.0\times 10^{2}$--$2.2\times 10^{3}$ & $1.6$--$20$ & $9.0$--$21$ & $2.1$--$8.4$ \\
\bottomrule
\end{tabular}%
}
\label{tab:moons}
\end{table}

\noindent with a piston velocity of $w_T=9\times10^{-3}$~m~s$^{-1}$, where $T_0=-3.94~^\circ$C is the reference freezing point (Fig.~\ref{fig:sim_setup}c). This piston velocity is chosen to be large such that the actual temperature at the surface grids deviates from the prescribed $T_s$ by less than $10^{-5}$~K.

We apply a vertical resolution of 900~m near the ice-ocean interface, increasing to approximately 6~km in the ocean interior, and decreasing to approximately 3~km near the seafloor. The horizontal grid spacing is $0.25^\circ$, chosen to resolve energy-containing baroclinic eddies, with an estimated characteristic scale of approximately 99~km (equivalent to approximately $3.8^\circ$ in latitude at mid-depth; cf. \ref{app:scale}). The meridional domain extends from 85.5$^\circ$S to 85.5$^\circ$N to avoid numerical singularities at the poles. To reduce computational cost, the zonal domain is restricted to a 15$^\circ$ sector with periodic boundary conditions, corresponding to an assumed 24-fold symmetry. All integrated quantities shown in this work are scaled to the full 360$^\circ$ domain.

The background horizontal and vertical diffusivities are $\kappa_h=4\times10^{-3}$~m$^2$~s$^{-1}$ and $\kappa_r=5\times10^{-4}$~m$^2$~s$^{-1}$, respectively. The corresponding viscosities ($\nu_h,\nu_r$) are set to ten times the diffusivities to ensure numerical stability. Smagorinsky viscosity is additionally applied to damp grid-scale numerical noise. Because slantwise convective motions occur at scales too small to be fully resolved in these global simulations, we represent their effects using the slantwise convection parameterization developed by \cite{zeng2026parameterizing}. No-normal-flow and free-slip boundary conditions are applied at both the upper and lower boundaries. To prevent long-term drift of the horizontal velocities, a linear bottom drag relaxes the bottom horizontal velocity toward zero with a piston velocity of $w_u=10^{-4}$~m~s$^{-1}$. We also conduct sensitivity tests with reduced bottom heat flux and an alternative convection scheme (\ref{app:sens}). In these tests, we use a coarser horizontal resolution of $0.5^\circ$ to reduce computational cost, and adjust the horizontal diffusivities and viscosities according to the Kolmogorov scaling, $\nu_h,\kappa_h \propto L_{\rm grid}^{4/3}$ \citep[cf. Appendix~B in][]{zeng2021ocean}. All simulations are integrated to a statistically steady state, in which the horizontally integrated vertical heat flux matches the prescribed bottom heat flux at all levels to within 10\%. 


\subsection{Results}\label{subsec:results}

\begin{figure}
    \centering
    \includegraphics[width=1.0\linewidth]{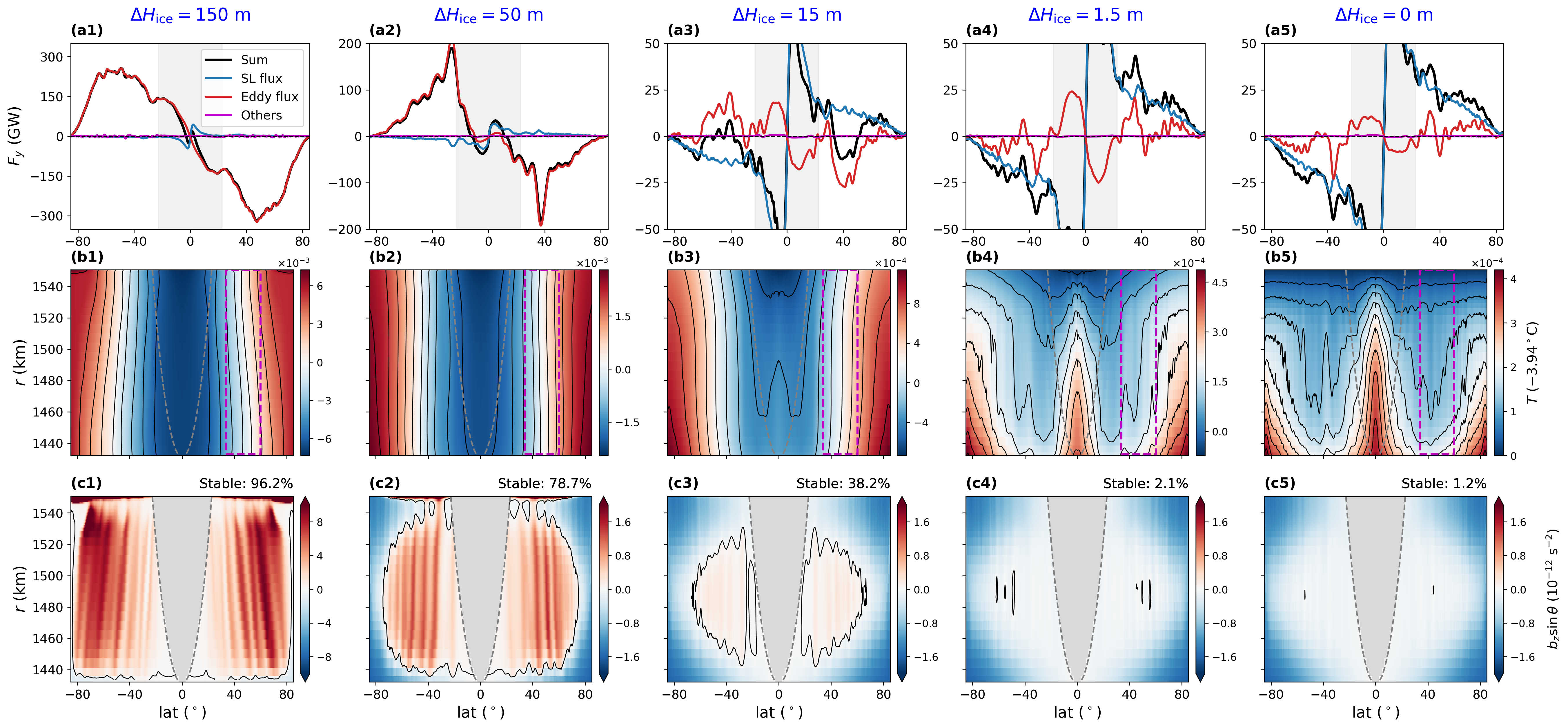}
    \caption{\textbf{Meridional heat transport and stratification.} From left to right, the five columns correspond to simulations with $\Delta H_{\mathrm{ice}}=150$, 50, 15, 1.5, and 0~m, respectively. Panels (a) show the vertically integrated meridional heat transport. Red, blue, purple, and black lines represent the transport by resolved eddies, parameterized slantwise convection, the combined contribution from background diffusion and mean circulation, and total transport, respectively (see Appendix~\ref{app:Qydecomp} for details). Note that the resolved eddy contribution may include resolved convection and therefore cannot be attributed entirely to baroclinic eddies where the stratification is unstable. Gray shading indicates regions outside the tangent cylinder. Panels (b) show the zonal-mean temperature $\overline{T}$, with gray dashed lines indicating the tangent cylinder. The magenta box indicates regions shown in Fig.~\ref{fig:heat_arrow}. Panels (c) show the stability measure, $(\partial \overline{b}/\partial z)\sin\theta$, where $z$ denotes the direction along the rotation axis. Positive and negative values indicate stable and unstable stratification along the rotation axis, respectively. Black lines mark the zero contours. This criterion applies in the low-Rossby-number regime relevant to convection in icy moon oceans and differs from the conventional radial stability criterion, $N^2\equiv \partial \overline{b}/\partial r$. Regions outside the tangent cylinder are masked in (c) because the stability criterion for slantwise convection may not apply there \citep{zeng2025symmetric}.}
    \label{fig:europa_simulation}
\end{figure}
\begin{figure}
    \centering
    \includegraphics[width=1.0\linewidth]{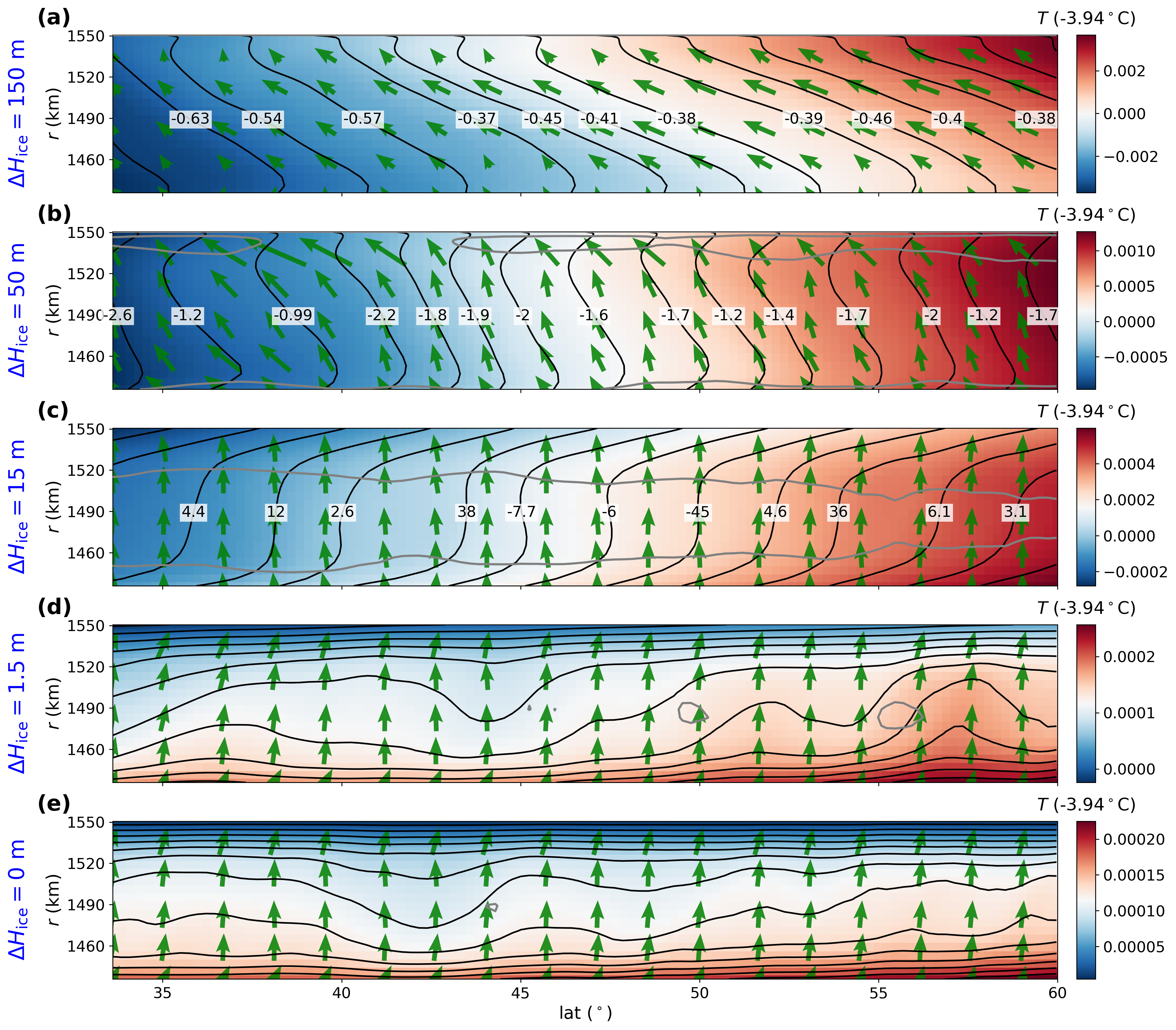}
    \caption{\textbf{Heat flux and isopycnal slopes.} Shading and black contours show the zonal-mean, time-averaged temperature. Gray contours mark $\partial b/\partial z \sin{\theta}=0$, i.e., boundaries between stable and unstable stratification. Contour labels in (a)--(c) give the isopycnal slope $s$ at mid-depth ($r=1490$~km), and green arrows show the total heat flux. The aspect ratio of the plots represents the realistic aspect ratio at mid-depth of the ocean.}
    \label{fig:heat_arrow}
\end{figure}

The simulations show a transition from a baroclinic-eddy-dominated regime to a slantwise-convection-dominated regime as $\Delta H_{\mathrm{ice}}$ decreases, consistent with the theoretical prediction (Fig.~\ref{fig:europa_simulation}). The simulation with $\Delta H_{\mathrm{ice}}=150$~m lies in the baroclinic-eddy-dominated regime. The meridional heat transport is dominated by resolved eddies and is equatorward (Fig.~\ref{fig:europa_simulation}a1). Most of the ocean is stably stratified, with instability confined to relatively small regions near the boundaries (Fig.~\ref{fig:europa_simulation}b1~\&~c1). In the ocean interior, the heat transport is approximately aligned with isopycnals, consistent with the adiabatic assumption (Fig.~\ref{fig:heat_arrow}a). Within the tangent cylinder, jets exhibit pronounced shear along the rotation axis, consistent with the thermal wind balance (see Appendix~\ref{app:thermal-wind}).

The simulations with $\Delta H_{\mathrm{ice}}=50$~m and $\Delta H_{\mathrm{ice}}=15$~m are near the predicted transitional thickness contrast, $\Delta H_{\mathrm{ice},c}\approx 25 $~m. In the $\Delta H_{\mathrm{ice}}=50$~m simulation, the meridional heat transport is still dominated by baroclinic eddies (Fig.~\ref{fig:europa_simulation}a2), but regions near the poles become unstable (Fig.~\ref{fig:europa_simulation}b2~\&~c2). In the midlatitude ocean interior, the heat flux remains approximately aligned with the isopycnals (Fig.~\ref{fig:heat_arrow}b).

In the $\Delta H_{\mathrm{ice}}=15$~m simulation, parameterized  slantwise convection makes a substantial contribution to heat transport, particularly at high latitudes. Within the tangent cylinder, the meridional heat transport contributions from parameterized slantwise convection and resolved eddies become comparable (compare the blue and red lines in Fig.~\ref{fig:europa_simulation}a3). At mid-latitudes (approximately 30--60$^\circ$), the ocean interior remains stably stratified, favoring baroclinic eddies that dominate the equatorward heat transport (Fig.~\ref{fig:europa_simulation}a3--c3). The isopycnals in this region are much steeper than in cases with larger $\Delta H_{\mathrm{ice}}$, and in some areas their slopes have the opposite sign (Fig.~\ref{fig:heat_arrow}c). At higher latitudes, the stratification becomes unstable, favoring slantwise convection, which transports heat poleward (Fig.~\ref{fig:europa_simulation}a3--c3). Thermal wind shear persists in both $\Delta H_{\rm ice}=50$~m and 15~m simulations, although the shear is weaker than in the 150~m simulation, consistent with the weaker meridional buoyancy gradient (see Appendix~\ref{app:thermal-wind}). At low latitudes, parameterized slantwise convection dominates the meridional heat flux, although we note that our convection parameterization may not be adequate outside the tangent cylinder \citep{zeng2026parameterizing}, so the specific magnitude of the parameterized heat flux there should be treated with caution.

The simulations with $\Delta H_{\mathrm{ice}}=1.5$ and 0~m fall into the slantwise-convection-dominated regime. Their meridional heat transport is dominated by parameterized slantwise convection (blue lines in Fig.~\ref{fig:europa_simulation}a4~\&~a5). Virtually all of the ocean stratification is unstable or close to neutral (Fig.~\ref{fig:europa_simulation}b4, b5, c4, c5), consistent with the dominance of slantwise convection. Heat transport is no longer adiabatic, with heat fluxes crossing isopycnals (Fig.~\ref{fig:heat_arrow}d~\&~e). Within the tangent cylinder, the zonal flow features alternating jets that are approximately barotropic along the rotation axis (see Appendix~\ref{app:thermal-wind}).

The interior of the $\Delta H_{\mathrm{ice}}=150$~m simulation and the stably stratified midlatitude interior of the $\Delta H_{\mathrm{ice}}=50$~m simulation allow us to assess the assumptions underlying the scaling in Section~\ref{sec:theory}. We first diagnose the RMS vertical isopycnal displacements. They are broadly consistent with our scaling law, but somewhat larger than those predicted using the prefactor inferred from the simulations of \citet{kang2023modulation} (Fig.~\ref{fig:mixing-length}). This may be due to the higher viscosity in our simulations, which may reduce the eddy velocity, requiring a larger vertical isopycnal displacement to sustain the same eddy streamfunction. Overall, the scaling captures the order of magnitude of the vertical isopycnal displacement across different simulation setups (see \ref{app:scale} for details). Taking $k_s=k_D=5.1$, the isopycnal slope scaling (Equation~\ref{eq:s_prefactor}) predicts slopes of $|s| \approx 0.42$ and $1.24$ for the $\Delta H_{\rm ice}=150$~m and $\Delta H_{\rm ice}=50$~m simulations, respectively. These predictions are broadly consistent with the diagnosed slopes in the stably stratified regions (Fig.~\ref{fig:heat_arrow}a~\&~b). The estimated horizontal eddy length scale is also comparable to the predicted $\beta$-scale (\ref{app:scale}).

In addition to these simulations, we conducted sensitivity tests with reduced bottom buoyancy flux and different convection schemes (\ref{app:sens}), and examined our scalings using simulations from \cite{kang2023modulation} and \cite{kvorka2024role} (see Section~\ref{sec:comparison} for detailed discussion). Different representations of underresolved slantwise convection may affect its quantitative contribution to ocean heat transport. For example, traditional ``convective adjustment'' schemes or simulations with substantially underresolved convection may fail to capture poleward convective heat transport (cf. \cite{zeng2026parameterizing} and Appendix~\ref{app:sens_conv}). Therefore, we classify the simulated regimes based on ocean stratification within the tangent cylinder: if more than 50\% of the ocean volume in this region is stably stratified, we classify the simulation as baroclinic-eddy-dominated; otherwise, we classify it as slantwise-convection-dominated. We restrict the classification to within the tangent cylinder because, outside this region, the baroclinic eddy scalings in Section~\ref{sec:theory} may not apply, and convection is dominated by equatorial rolls rather than slantwise convection, making the stability criterion inapplicable \citep{ashkenazy2021dynamic,bire2022exploring,zeng2025symmetric}. In our simulations using the slantwise convection parameterization, which captures poleward convective heat transport, this stratification-based classification is consistent with the change in the direction of meridional heat transport. 

Overall, our simulations and those of \cite{kang2023modulation} and \cite{kvorka2024role} are broadly consistent with our scaling prediction (Fig.~\ref{fig:moon_Hice}). Among the simulations of \cite{kang2023modulation} with $R=250$~km, some deviations occur at the highest prescribed bottom heat flux. Our scaling predicts a baroclinic-eddy-dominated regime, but the imposed ice shell thickness contrast ($4.5$~km) is relatively close to the predicted critical value ($2.2$~km). In both the default simulation and the sensitivity simulation with enhanced ice-ocean heat exchange, convection is underresolved and not explicitly parameterized. The fractions of stably stratified ocean volume within the tangent cylinder are 38\% and 42\%, respectively, placing both simulations in the slantwise-convection-dominated regime according to our diagnostic criterion. In contrast, this fraction increases to 61\% in the simulation using the ``convective adjustment'' scheme, placing it in the baroclinic-eddy-dominated regime. These discrepancies may reflect uncertainties in how the regime transition is diagnosed and how convection is represented. Nevertheless, these results indicate that our scaling law captures the order of magnitude of the critical ice shell thickness contrast.

\section{Application to different icy moons}\label{sec:moons}

\begin{figure}
    \centering
    \includegraphics[width=1.0\linewidth]{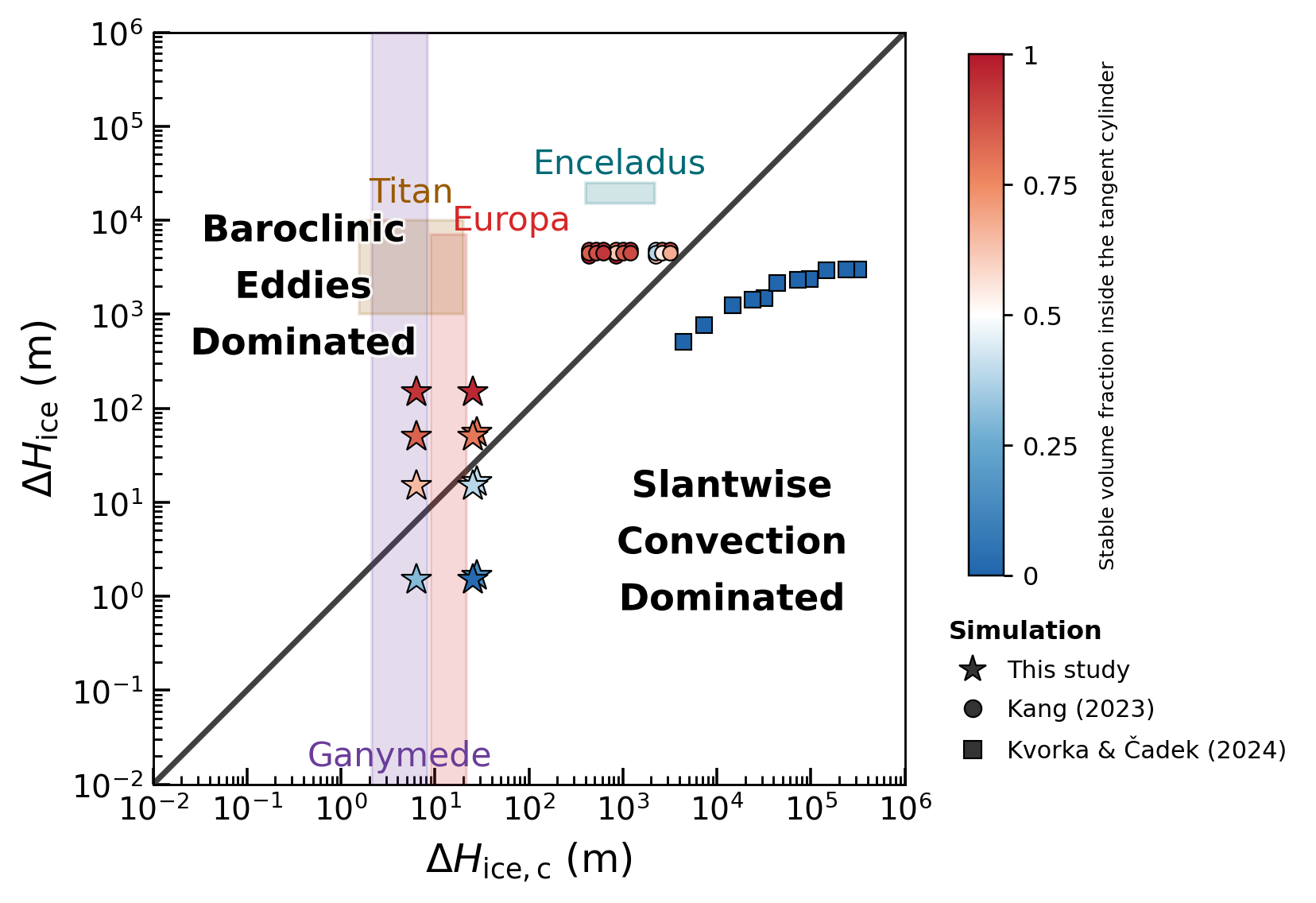}
    \caption{\textbf{Ocean heat transport regimes for different icy moons.} The horizontal axis shows the critical equator-to-pole ice thickness contrast $\Delta H_{\mathrm{ice},c}$ predicted by Equation~\ref{eq:HiceScale}. The vertical axis shows the equator-to-pole ice shell thickness contrast, $\Delta H_{\rm ice}$, from simulations or inferred from observational constraints for icy moons. The black one-to-one line marks the estimated transition between the baroclinic-eddy-dominated regime above the line and the slantwise-convection-dominated regime below it. Shaded rectangles indicate the parameter ranges considered for each moon. The horizontal ranges are calculated using the planetary parameters listed in Table~\ref{tab:moons}. The vertical ranges are based on observationally constrained models: Enceladus from \cite{hemingway2019enceladus}; Europa from \cite{nimmo2007global}; Titan from \cite{soderlund2020ice}; and Ganymede spans the full plotted vertical range because no observational constraint on its equator-to-pole thickness contrast is adopted (cf. Sections~\ref{sec:intro} and \ref{sec:moons} for details). Markers denote simulation results. Marker shapes distinguish the simulations: stars for this study, circles for \cite{kang2023modulation}, and squares for \cite{kvorka2024role}. Marker colors indicate the fraction of the ocean volume within the tangent cylinder that is stably stratified along the rotation axis. Red and blue indicate baroclinic-eddy-dominated and slantwise-convection-dominated regimes, respectively, with white indicating the 50\% threshold between the two regimes. For clarity, markers for sensitivity experiments that share the same coordinates as their corresponding control experiments are slightly offset and plotted behind the control markers. The simulations with $\Delta H_{\rm ice}=0$~m are not shown on the logarithmic vertical axis. Slantwise convection dominates heat transport in these simulations, consistent with the theoretical prediction.}
    \label{fig:moon_Hice}
\end{figure}

In this section, we apply the scaling law (Equation~\ref{eq:HiceScale}) to estimate the ocean heat transport regimes of different icy moons, using the parameter ranges listed in Table~\ref{tab:moons}. In Fig.~\ref{fig:moon_Hice}, baroclinic eddies are expected to dominate meridional heat transport above the one-to-one line ($\Delta H_{\rm ice}>\Delta H_{\mathrm{ice},c}$) and slantwise convection below it ($\Delta H_{\rm ice}<\Delta H_{\mathrm{ice},c}$). We then discuss the implications for ice shell geometry: since our work focuses on ocean heat transport, we ask whether it alone can maintain a non-uniform ice shell against ice flow, which tends to smooth ice shell thickness variations. The effects of spatially varying tidal heating on ice shell geometry \citep[e.g.,][]{beuthe2019enceladus,kang2020spontaneous} are not discussed here.

For Europa and Ganymede, the predicted critical ice shell thickness contrasts are $\Delta H_{\mathrm{ice},c} \approx 10$--20~m and 2--8~m, respectively. Their actual equator-to-pole thickness contrasts are less well constrained, leaving their ocean heat transport regimes uncertain. If their thickness contrasts exceed $\Delta H_{\mathrm{ice},c}$, baroclinic eddies transport heat toward thicker-ice regions and tend to smooth ice shell thickness variations, whereas at smaller contrasts, slantwise convection becomes important and favors a poleward-thinning ice shell. Thus, $\Delta H_{\mathrm{ice},c}$ provides a characteristic upper scale for the thickness contrast that ocean heat transport alone could maintain against ice flow.

For Enceladus, the predicted critical ice shell thickness contrast is approximately 0.4--2.2~km, below the inferred equator-to-pole thickness contrast of approximately 20~km \citep{hemingway2019enceladus}. Enceladus is therefore predicted to lie in the baroclinic-eddy-dominated regime, consistent with previous studies \citep[e.g.,][]{kang2022different,kang2023modulation,zeng2024effect}. In this regime, baroclinic eddies transport heat equatorward where ice is thicker, favoring melting there and tending to reduce the thickness contrast. Therefore, ocean heat transport alone is unlikely to maintain the observed poleward-thinning ice geometry on Enceladus.

For Titan, the predicted critical thickness contrast is $\Delta H_{\mathrm{ice},c}\approx 2$--20~m. Under the assumptions of a global subsurface ocean and Airy isostasy, Titan's observed topography is consistent with kilometer-scale ice shell thickness variations \citep{soderlund2020ice}. This would place Titan well within the baroclinic-eddy-dominated regime, where ocean heat transport would tend to smooth the inferred thickness variations, as on Enceladus. However, lateral density variations within the ice shell provide an alternative explanation for the observed topography \citep{vcadek2021density}, and the existence of a global subsurface ocean has itself been challenged \citep{petricca2025titan}.

\section{Comparison with previous studies}\label{sec:comparison}

In this section, we compare our results with previous studies on the competition between slantwise convection and baroclinic eddies. Linear instability analyses can predict the fastest-growing instability during the initial development of a flow for a prescribed background state, providing insight into the competition between these two processes. On an $f$-plane, \cite{stone1966non,stone_baroclinic_1971} investigated the relative growth rates of baroclinic instability (relevant to baroclinic eddies) and symmetric instability (relevant to slantwise convection). \cite{stone1966non} found that the fastest-growing mode changes from symmetric to baroclinic as $\mathrm{Ri}$ increases through approximately unity, where $\Ri \equiv N^2/\Lambda^2$ is the Richardson number, $N^2\equiv\partial b/\partial r$, and $\Lambda=\partial u /\partial r$ is the vertical shear of the zonal flow. \citet{stone_baroclinic_1971} further showed that nonhydrostatic effects modify the relative growth rates of these instabilities. \cite{jeffery_effect_2009} extended the analysis to a tilted $f$-plane and showed that the transition Richardson number can exceed unity for positive vertical shear ($\Lambda>0$). 

Our scaling in Section~\ref{sec:theory} assumes a stably stratified, baroclinic-eddy-dominated regime, for which $\Ri>1$ is expected. In this regime, we can estimate $\Ri$ using the thermal wind balance, $|f\Lambda|\sim|\partial_y b|$, where $f= 2 \Omega \sin{\theta}$ is the Coriolis parameter. With $|s|=|\partial_y b|/N^2$ (note that these theories assume $N^2>0$) and $|s \partial_y b| \sim B_{\rm bot}^{2/5} \beta^{4/5}$ (Equation~\ref{eq:s_prefactor}), we have $\mathrm{Ri} \sim (f/\beta L_\beta)^2 \sim (R/L_\beta)^2$. In icy moon oceans, $R/L_\beta \gg 1$ (Table~\ref{tab:moons}), consistent with the $\Ri>1$ criterion. However, this criterion assumes a prescribed, stably stratified background state, but does not determine the stratification itself. When baroclinic eddies dominate, $\mathrm{Ri} \gg 1$ remains valid, even near the transition. Therefore, the Richardson number criterion itself cannot predict the transition considered here.

In the context of Earth's ocean mixed layer, \cite{callies_baroclinic_2018} studied the competition between baroclinic eddies and convection by comparing the destabilizing vertical buoyancy flux ($B_{\rm bot}$) that drives convection with the restratifying flux ($B_{\rm BC}$) associated with baroclinic eddies \citep{fox2008parameterization,callies2018note}. They characterized the competition using $\epsilon \equiv B_{\mathrm{bot}}/B_{\rm BC} = B_{\mathrm{bot}}/ (f\Lambda^2H^2)$, where $H$ is the mixed layer depth. This approach is conceptually similar to ours, although we adopt a different scaling for the baroclinic eddy buoyancy flux because of the different dynamical regimes considered. First, their simulations used an $f$-plane. Without the $\beta$-effect limiting eddy growth, the eddy size is ultimately constrained by the horizontal domain scale. In contrast, for icy moon oceans, the planetary radius is much larger than the $\beta$-scale, and the eddy scale is therefore not expected to be constrained by the horizontal domain scale (Table~\ref{tab:moons}). Second, they explored a parameter regime with $\Lambda/f=1$, corresponding to an order-unity shear-based Rossby number. This differs from the regime relevant to the interior of icy moon oceans, where the shear-based Rossby number is expected to be much smaller than unity (cf. Appendix~\ref{app:thermal-wind}). Therefore, these Earth-ocean-based results may not be directly applicable to the different dynamical regime relevant to icy moon oceans.

For icy moon oceans, \cite{kvorka2024role} studied how pressure-dependent freezing point variations at the ice-ocean interface affect convection and ocean heat transport, with a focus on Titan. They coupled ocean circulation to the evolution of the ice shell, allowing the local freezing point to co-evolve with ice shell thickness. Their simulations fall within the slantwise-convection-dominated regime under our framework (Fig.~\ref{fig:moon_Hice}), consistent with the simulation results. However, these simulations occupy a different regime from that expected for Titan. This is because the effective vertical buoyancy flux in the simulations is much larger than the estimates for Titan, and the meridional buoyancy gradient is weaker for a given ice shell thickness contrast (see \ref{app:kvorka} for detailed derivation). Both differences favor stronger slantwise convection relative to baroclinic eddies, so that the heat transport regime in these simulations should not be directly extrapolated to Titan's ocean.

In \citet{kang2023modulation}, the simulations explored the baroclinic-eddy-dominated regime, with some cases near the transition (Fig.~\ref{fig:moon_Hice}). These results are generally consistent with our scaling law, providing further support for the predicted regime transition. In their theoretical analyses, \citet{kang2023modulation} and \citet{wang2026tug} (hereafter \textit{KWL}) related the transition from complete to incomplete meridional deflection of bottom heating to the geometry of the isopycnals, as discussed in Section~\ref{sec:intro}. They examined when bottom heating can reach regions beneath thinner ice, instead of being entirely redirected toward thicker-ice regions by baroclinic eddies (the ``incomplete heat deflection'' regime in \textit{KWL}). This transition, however, does not necessarily correspond to a change in the dominant heat transport mechanism considered in this study. The \textit{KWL} criterion predicts when isopycnals become steeper than the domain aspect ratio, so that they intersect the seafloor and allow some of the bottom heating to reach the ice-ocean interface near the poles. However, baroclinic eddies can still dominate both vertical and meridional heat transport even when the isopycnal slope exceeds the domain aspect ratio. Our $\Delta H_{\rm ice}=150$~m simulation illustrates this distinction. In this simulation, isopycnals intersect the seafloor, placing the ocean in the ``incomplete heat deflection'' regime of \textit{KWL}, while most of the ocean remains stably stratified and the net meridional heat transport is still dominated by baroclinic eddies.




\section{Discussion}\label{sec:discussion}

In this study, we combine theoretical scaling and global ocean simulations to investigate whether baroclinic eddies or slantwise convection dominates heat transport in different icy moon oceans. Because slantwise convection occurs at scales too small to resolve in global simulations, we represent its heat transport using the parameterization developed by \cite{zeng2026parameterizing}. Our sensitivity tests with another convection scheme, together with simulations from \cite{kang2023modulation}, suggest that the qualitative regime transition is robust across different numerical approaches. This is expected, because our transition criterion is derived purely from baroclinic-eddy theories. Nevertheless, the quantitative meridional heat transport in the slantwise-convection-dominated regime is sensitive to the representation of convection. The scheme used here captures the direction and order of magnitude of the integrated meridional heat transport within the tangent cylinder \citep{zeng2026parameterizing}. In our simulations, part of the convective heat transport is carried by underresolved motions within the resolved eddy field, which likely leads to an underestimate of the total poleward convective heat transport. Our results therefore provide a more robust prediction of the regime transition than of the precise magnitude of heat transport in the slantwise-convection-dominated regime.

We derive the transition criterion based on vertical heat transport, whereas meridional heat transport more directly affects ice shell geometry through heat redistribution across latitudes and the resulting freezing and melting. The ratio of meridional to vertical heat flux associated with slantwise convection is of order unity \citep[cf. Fig.~3c,d in][]{zeng2026slantwise}. Near the transition, baroclinic eddies are also expected to have comparable vertical and meridional buoyancy fluxes, because $|B_{r,\rm BC}/B_{y,\rm BC}|=|s|$ is generally of order unity (Table~\ref{tab:moons}). Therefore, the transitions in the dominant mechanisms of vertical and meridional heat transport are expected to occur over similar parameter ranges. For Enceladus, the critical isopycnal slope can reach order ten, implying a much weaker meridional than vertical baroclinic eddy flux near the transition. Slantwise convection may therefore already dominate meridional heat transport at the predicted transition, even if its contribution to vertical transport remains relatively small. Simulations near the transition in \cite{kang2023modulation} with Enceladus-like parameters do not show a reversal of meridional heat transport, possibly due to uncertainties in the transitional regime or underresolved slantwise convection that fails to capture poleward convective heat transport (Appendix~\ref{app:sens_conv}). Nevertheless, this does not change our prediction for Enceladus, as its inferred ice shell thickness contrast is well above the predicted threshold. We therefore expect most of its ocean to remain stably stratified, with baroclinic eddies dominating both vertical and meridional heat transport.

In our simulations, we assume that the ice shell gets thinner toward the poles, so that the freezing point is lower at the equator and baroclinic eddies transport heat equatorward \citep{zhang2026does,kang2026subsurface}. This configuration is consistent with the observationally inferred ice shell geometry of Enceladus and with theoretical expectations, because polar-amplified tidal heating \citep{beuthe2013spatial,choblet2017powering} and poleward heat transport by slantwise convection both favor thinner polar ice shells, while ice flow and baroclinic eddies tend to smooth out ice thickness gradients. However, the meridional buoyancy gradient may be reversed even with a poleward-thinning ice shell. For example, in a low-salinity Enceladus ocean, thermal expansivity may become negative, reversing the meridional buoyancy gradient. Negative thermal expansivity can also produce a globally stratified upper ocean that suppresses convection \citep{zeng2021ocean}, and this regime is not considered here. Alternatively, if ice freezes at the poles and melts near the equator, salt rejection and freshwater input would generate a meridional salinity gradient that could reverse the buoyancy gradient. However, such freezing-melting patterns would require a poleward-thinning ice shell to be out of equilibrium \citep{zeng2024effect}, and this scenario is not considered here. The effects of such reversed buoyancy gradients, as well as ice-ocean interface slopes, on baroclinic eddy heat transport have been examined by \cite{zhang2026does}. It should be noted that, even if the meridional buoyancy gradient is reversed, we still expect baroclinic eddies to reduce ice shell thickness variations because they transport heat down the temperature gradient.

Even if we assume that the surface buoyancy increases poleward, the magnitude of the buoyancy gradient may still be modified by salinity. \cite{kang2022different} argued that salinity's contribution to buoyancy becomes comparable to that of temperature for moons with radii smaller than or comparable to that of Enceladus. Simulations in \cite{kang2022does} and \cite{kang2024nonsynchronous} showed that, under Enceladus-like conditions, salinity variations enhance the thermally induced surface buoyancy gradient, with a relative contribution of order unity or smaller. These results suggest that, under the scenario considered in this study, salinity may reduce the critical ice thickness contrast, $\Delta H_{\mathrm{ice},c}$, without changing its order of magnitude.

\section{Conclusions}\label{sec:conclusion}

In this work, we studied the transition between slantwise-convection-dominated and baroclinic-eddy-dominated regimes of heat transport in icy moon oceans. We derived a scaling law for the critical equator-to-pole ice shell thickness contrast separating these two regimes (Equation~\ref{eq:HiceScale} and Fig.~\ref{fig:moon_Hice}). This criterion is based on the point at which baroclinic eddies can no longer sustain the upward buoyancy flux required by bottom heating, so that slantwise convection must contribute to heat transport and eventually becomes dominant with increasing bottom heating or decreasing ice thickness contrast (Fig.~\ref{fig:transition_sketch}). We then tested this scaling using global ocean simulations, which show a transition consistent with the theoretical prediction.

For Enceladus, we predict the critical thickness contrast to be 0.4--2.2~km, much smaller than the inferred equator-to-pole ice shell thickness contrast of 20~km \citep{hemingway2019enceladus}. This suggests that meridional heat transport is dominated by baroclinic eddies and is directed equatorward, consistent with previous studies \citep{kang2022different,kang2023modulation,zeng2024effect}. For Titan, the predicted critical thickness contrast is $\Delta H_{\mathrm{ice},c}\approx 2$--20~m. Assuming a global subsurface ocean and an equator-to-pole ice thickness contrast of several kilometers, Titan's ocean would also lie in the baroclinic-eddy-dominated regime. In both cases, equatorward heat transport by baroclinic eddies would tend to reduce ice thickness variations rather than maintain them. Therefore, ocean heat transport alone is unlikely to maintain the inferred poleward-thinning ice shell geometry on these moons. 

For Europa and Ganymede, the predicted critical thickness contrasts are approximately 10--20~m and 2--8~m, respectively. Above these thresholds, baroclinic eddies are expected to dominate ocean heat transport and would tend to reduce ice thickness variations, while below them, slantwise convection may help maintain a poleward-thinning ice shell. These critical values therefore provide approximate upper scales for ice thickness variations that ocean heat transport alone could maintain. However, ice shell geometry is also influenced by other processes, including heterogeneous tidal heating and ice flow, and may not be in a steady state. Future missions may provide better constraints on ice shell thickness variations, helping to assess the role of ocean heat transport in shaping the ice shells.

\appendix

\section{Derived quantities for different icy moons}\label{app:moon_parameter}

To obtain the values in Table~\ref{tab:moons}, we calculate the derived quantities for different interior models of each icy moon, using planetary parameters from \cite{vance2018geophysical} and the corresponding ocean water properties following Table~1 of \cite{soderlund2019ocean} (Table~\ref{tab:soderlund19}). Cases with negative thermal expansivities are excluded here, because when $\alpha_T<0$, bottom heating stabilizes the ocean rather than driving convection \citep{zeng2021ocean}. For each icy moon, we then take the minimum and maximum values across the models to obtain the ranges shown in Table~\ref{tab:moons}.

\begin{table}[h]
\caption{\textbf{Ocean parameters and derived quantities for different icy moons.} The upper section lists the input parameters from different interior models \citep{vance2018geophysical} and corresponding ocean water compositions, following Table~1 of \cite{soderlund2019ocean}. The lower section lists the derived quantities calculated for each model. Cases with negative thermal expansivity are excluded. For $s_c$, we apply $k_s=k_D=5.1$.}
\label{tab:soderlund19}
\centering
\setlength{\tabcolsep}{3pt}
\resizebox{\linewidth}{!}{%
\begin{tabular}{llcccc}
\toprule
Parameter & Composition & Enceladus & Titan & Europa & Ganymede \\
\midrule
 & MgSO$_4$ (10 wt\%) & $13, 63$ & $91, 333, 403$ & $103, 131$ & $287, 493$ \\
$D$ (km) & Seawater & $12, 55$ & --- & $99, 126$ & --- \\
 & Water & --- & $130, 369, 420$ & $97, 124$ & $119, 361, 518$ \\
\midrule
 & MgSO$_4$ (10 wt\%) & $16, 83$ & $14, 17, 19$ & $24, 123$ & $18, 25$ \\
$Q_{\rm bot}$ (mW m$^{-2}$) & Seawater & $16, 82$ & --- & $23, 121$ & --- \\
 & Water & --- & $14, 18, 20$ & $24, 119$ & $16, 20, 107$ \\
\midrule
 & MgSO$_4$ (10 wt\%) & $1.11, 1.11$ & $1.20, 1.23, 1.24$ & $1.15, 1.14$ & $1.23, 1.24$ \\
$\rho_w$ ($10^3$ kg m$^{-3}$) & Seawater & $1.02, 1.02$ & --- & $1.07, 1.07$ & --- \\
 & Water & --- & $1.11, 1.14, 1.14$ & $1.04, 1.04$ & $1.11, 1.14, 1.14$ \\
\midrule
 & MgSO$_4$ (10 wt\%) & $3.6, 3.7$ & $2.1, 2.5, 2.8$ & $3.3, 3.5$ & $2.4, 3.0$ \\
$c_{pw}$ ($10^3$ J kg$^{-1}$ K$^{-1}$) & Seawater & $4.0, 4.0$ & --- & $3.8, 3.8$ & --- \\
 & Water & --- & $3.0, 3.5, 3.6$ & $3.9, 3.9$ & $3.0, 3.5, 3.7$ \\
\midrule
 & MgSO$_4$ (10 wt\%) & $1.2, 1.3$ & $0.4, 2.1, 2.7$ & $2.1, 2.3$ & $1.9, 3.2$ \\
$\alpha_T$ ($10^{-4}$ K$^{-1}$) & Seawater & $0.1, 0.1$ & --- & $2.5, 2.5$ & --- \\
 & Water & --- & $2.3, 4.0, 4.2$ & $1.9, 1.9$ & $2.2, 4.0, 4.4$ \\
\midrule
\midrule
 & MgSO$_4$ (10 wt\%) & $0.48, 2.63$ & $3.11, 16.3, 20.7$ & $17.3, 92.2$ & $16.2, 30.1$ \\
$B_{\rm bot}$ ($10^{-13}$ m$^2$ s$^{-3}$) & Seawater & $0.0392, 0.201$ & --- & $18.4, 96.7$ & --- \\
 & Water & --- & $13.5, 25.3, 28.7$ & $14.6, 72.5$ & $14.8, 28.1, 156$ \\
\midrule
 & MgSO$_4$ (10 wt\%) & $4.73, 16.3$ & $1.3, 3.43, 3.95$ & $3.52, 3.2$ & $4.65, 7.06$ \\
$|s_c|\simeq k_s |B_{\rm bot}|^{2/5}\beta^{4/5}|\partial_y b|_c^{-1}$ & Seawater & $7.21, 23.8$ & --- & $3.34, 3.05$ & --- \\
 & Water & --- & $1.39, 3.48, 3.86$ & $3.42, 3.18$ & $1.96, 5.24, 5.33$ \\
\midrule
 & MgSO$_4$ (10 wt\%) & $275, 196$ & $111, 79.5, 75.8$ & $160, 114$ & $128, 113$ \\
$R/L_\beta \sim R B_{\rm bot}^{-1/5} \beta^{3/5}$ & Seawater & $454, 327$ & --- & $158, 113$ & --- \\
 & Water & --- & $82.5, 72.8, 71$ & $165, 120$ & $130, 115, 81.3$ \\
\midrule
 & MgSO$_4$ (10 wt\%) & $756, 399$ & $20, 2.8, 2.08$ & $9.88, 19.4$ & $4.26, 2.14$ \\
$\Delta H_{{\rm ice},c}$ (m) & Seawater & $2.18\times 10^{3}, 1.27\times 10^{3}$ & --- & $8.97, 19.1$ & --- \\
 & Water & --- & $5.87, 1.73, 1.56$ & $10.5, 21.5$ & $8.4, 2.24, 3.97$ \\
\bottomrule
\end{tabular}
}
\end{table}

\section{Length scale}\label{app:scale}

We diagnose the RMS vertical isopycnal displacement $D_{e}$ in the baroclinic-eddy-dominated simulations of \cite{kang2023modulation} and this study. We define the background temperature $T_{\rm bg}$ as the time- and zonal-mean temperature, and calculate perturbations $T'=T-T_{\rm bg}$ using ten snapshots. At each latitude, depth, and snapshot, we estimate the local RMS vertical isopycnal displacement as \citep[cf. Equation~10 in][]{mcdougall2001temporal}

\begin{equation}
    D_{e} \equiv \frac{\overline{T'^2}^{1/2}}{|\partial_r T_{\rm bg}|},
\end{equation}

\noindent where the overbar denotes a zonal average over stably stratified grid cells within the tangent cylinder. To avoid excessive contributions from regions with weak vertical temperature gradients, we calculate a gradient-weighted average

\begin{equation}
    D_e^{\rm avg}\equiv \frac{\left\langle D_e|\partial_r T_{\rm bg}|\right\rangle}{\left\langle|\partial_r T_{\rm bg}|\right\rangle},
\end{equation}

\noindent where brackets denote a volume-weighted average over all stably stratified grid cells within the tangent cylinder and all ten snapshots.
 
Fitting the prefactor in Equation~\ref{eq:s_prefactor} using all six of our baroclinic-eddy-dominated simulations yields $k_D \approx 13.2$. These include two control simulations ($\Delta H_{\rm ice}=150$ and 50~m), three simulations with reduced bottom buoyancy flux ($\Delta H_{\rm ice}=150$, 50, and 15~m), and one simulation using the convective adjustment scheme ($\Delta H_{\rm ice}=50$~m). This estimate of $k_D$ differs by less than a factor of three from $k_D \approx 5.1$ inferred from the simulations of \cite{kang2023modulation} (Fig.~\ref{fig:mixing-length}). As discussed in the main text, this difference may be because the higher viscosity in our simulations may reduce the eddy velocity, thus requiring a larger isopycnal displacement to sustain the upward buoyancy flux required by bottom heating. We adopt $k_D=5.1$ throughout this study so that our simulations provide an independent test of the scaling prediction. Since $\Delta H_{\mathrm{ice},c}$ is proportional to $k_D$ (Equation~\ref{eq:HiceScale}), using $k_D=13.2$ instead would increase the predicted critical thickness contrast from 25 to 66~m in the control simulations and from 6.4 to 16.5~m in the simulations with reduced bottom heating. These results suggest that the scaling captures the order of magnitude of the critical thickness contrast, although its precise value depends on the choice of prefactor.

\begin{figure}[h]
    \centering
    \includegraphics[width=1.0\linewidth]{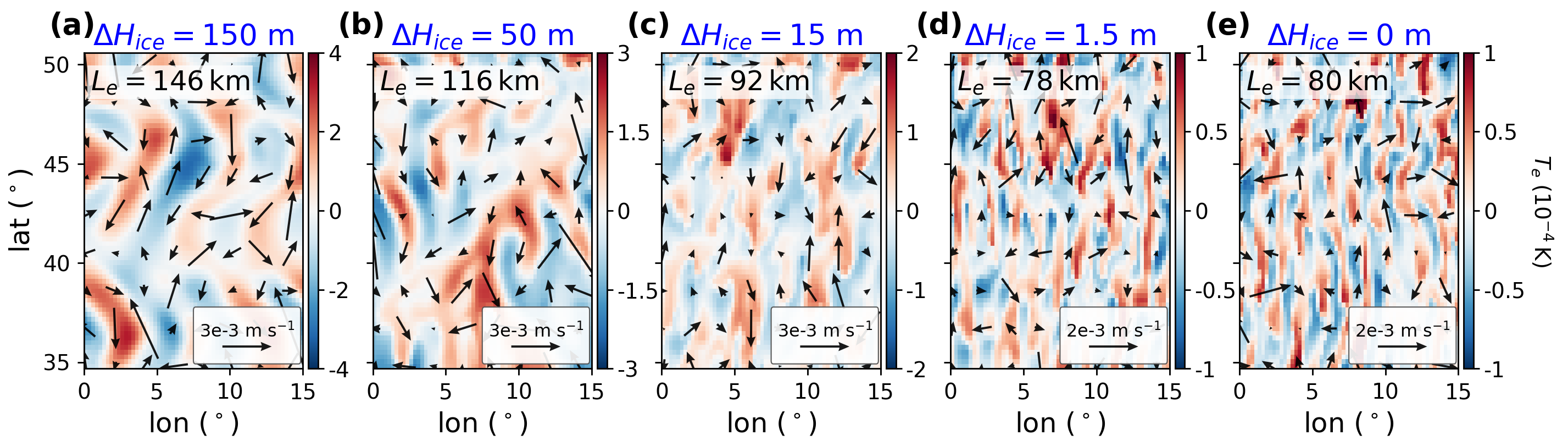}
    \caption{\textbf{Eddy size at mid-latitudes and mid-depth.} Color shading shows the temperature anomaly from the zonal mean ($T_e$), and arrows show the horizontal velocity. From left to right, the meridional eddy sizes diagnosed from EKE are labeled in the upper-left corner, corresponding to latitude at this radius ($r=1490$~km) as 5.62$^\circ$, 4.46$^\circ$, 3.54$^\circ$, 3.00$^\circ$, and 3.08$^\circ$.}
    \label{fig:eddy_size}
\end{figure}

Besides $D_{e}$, we also diagnose the characteristic horizontal eddy scales. The fields are expanded in Fourier modes in the periodic zonal direction and meridional eigenmodes of the spherical horizontal Laplacian subject to no-flux boundary conditions. Spectra are calculated at each radius and then radially averaged using shell-volume weights $r^2\Delta r$. We calculate characteristic length scales from three spectral diagnostics: eddy kinetic energy (EKE), $(|\widehat{u'}|^2+|\widehat{v'}|^2)/2$; temperature variance, $|\widehat{T'}|^2$; and meridional eddy heat flux co-spectrum, $|\mathrm{Re}(\widehat{v'}\widehat{T'}^{*})|$. The characteristic scales are defined as $L_i= 2 \pi/ k_i$, where $k_i=\sum_m P_m k_{i,m}/\sum_m P_m$ is the spectral-centroid wavenumber, $i\in\{x,y\}$, and $P_m$ is the radially averaged weight of mode $m$. The factor of $2\pi$ converts the characteristic wavenumber to a full wavelength, which is more consistent with the eddy sizes visible in the simulations (Fig.~\ref{fig:eddy_size}).

The three spectral diagnostics yield broadly comparable scales (Table~\ref{tab:lengthscale}). Using the same wavelength convention, the theoretical $\beta$-scale corresponds to $2\pi L_\beta \approx 99$~km for all five control simulations, which approximately matches the eddy scale observed in the baroclinic-eddy-dominated simulations ($\Delta H_{\mathrm{ice}}=150$ and 50~m). In the $\Delta H_{\mathrm{ice}}=1.5$ and 0~m simulations, the diagnosed eddy scales are substantially smaller, particularly in the zonal direction. Slantwise convection dominates heat transport in these two simulations, and the baroclinic-eddy scaling therefore no longer predicts the eddy size.

\begin{table}[h]
    \centering
    \begin{tabular}{@{}c|cc|cc|cc@{}}
        \toprule
        \multirow{2}{*}{$\Delta H_{\rm ice}$ (m)}
        & \multicolumn{2}{c|}{EKE}
        & \multicolumn{2}{c|}{$T'$ variance}
        & \multicolumn{2}{c}{$v'T'$ co-spectrum} \\
        \cmidrule(lr){2-3}\cmidrule(lr){4-5}\cmidrule(lr){6-7}
        & $L_x$ (km) & $L_y$ (km)
        & $L_x$ (km) & $L_y$ (km)
        & $L_x$ (km) & $L_y$ (km) \\
        \midrule
        150 & 106 & 146 & 122 & 131 & 113 & 136 \\
         50 &  77 & 116 & 105 & 131 &  83 & 112 \\
         15 &  57 &  92 &  56 &  76 &  53 &  76 \\
        1.5 &  51 &  78 &  46 &  62 &  46 &  64 \\
          0 &  51 &  80 &  46 &  62 &  46 &  63 \\
        \bottomrule
    \end{tabular}
    \caption{\textbf{Horizontal eddy scales.}
    $L_x$ and $L_y$ are the characteristic zonal and meridional scales
    derived from each spectral diagnostic.}
    \label{tab:lengthscale}
\end{table}

\section{Sensitivity tests}\label{app:sens}

\subsection{Sensitivity tests on bottom buoyancy flux}\label{app:sens_Bbot}

\begin{figure}
    \centering
    \includegraphics[width=1.0\linewidth]{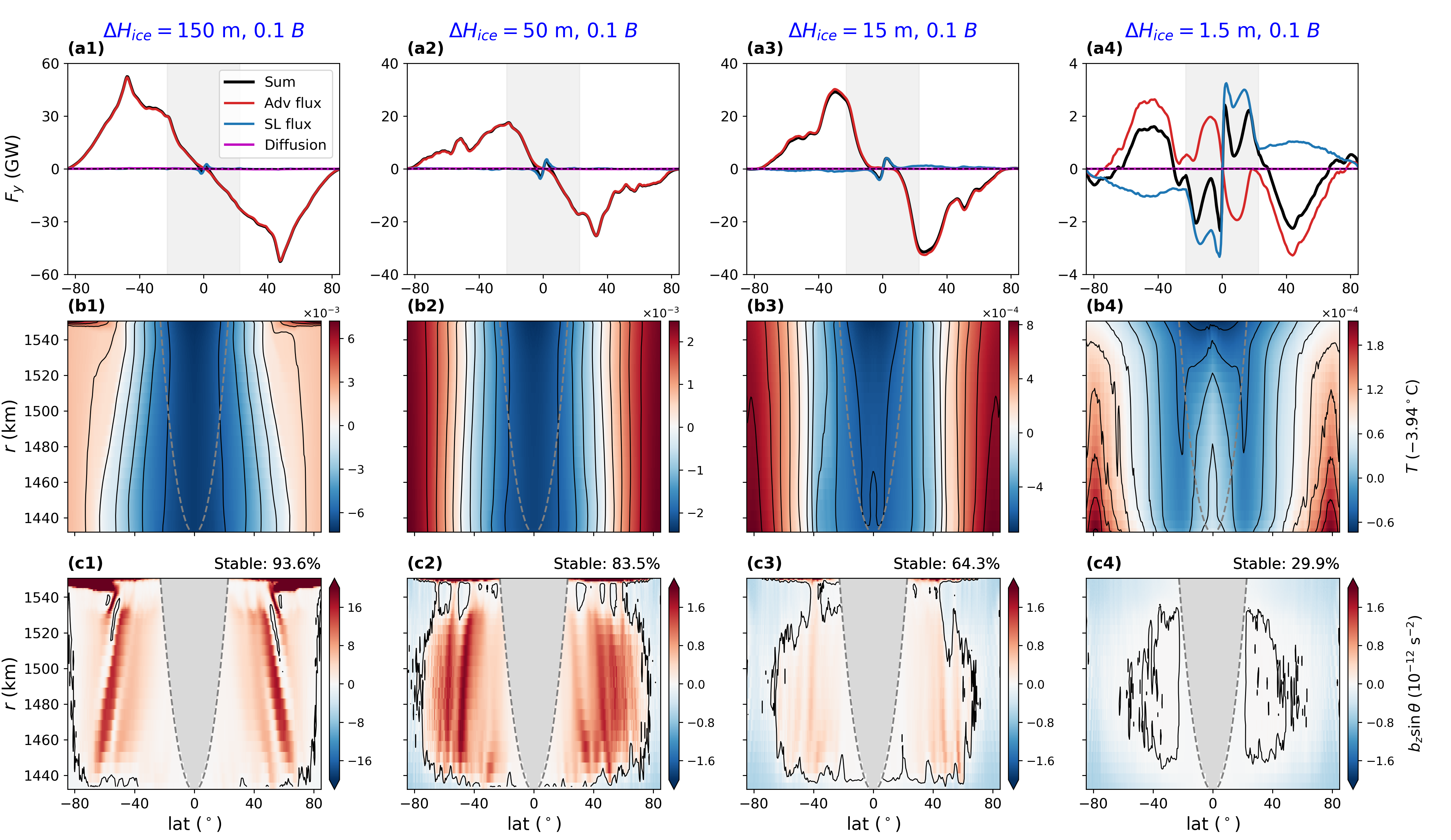}
    \caption{\textbf{Sensitivity test with decreased $B_{\rm bot}$.} The same as Fig.~\ref{fig:europa_simulation}, but with $B_{\rm bot}$ reduced by a factor of 10, and with a coarser resolution of $0.5^\circ$ in the horizontal direction. From left to right, the four columns correspond to $\Delta H_{\rm ice}=150$, 50, 15, and 1.5~m, respectively. Here, we combine the heat transport by the mean circulation and resolved eddies into the total advective contribution.}
    \label{fig:sens_Bbot}
\end{figure}

To test whether our scaling for the regime transition holds under different bottom heating conditions, we reduce the bottom heat flux by a factor of 10 and repeat the simulations with $\Delta H_{\rm ice}=150$, 50, 15, and 1.5~m. To reduce computational cost, we adopt a coarser horizontal resolution of $0.5^\circ$ for these simulations. The scaling predicts a critical ice thickness contrast of $\Delta H_{\mathrm{ice},c}\approx 6.4$~m. The simulation results are broadly consistent with this prediction when classified based on ocean stratification: the $\Delta H_{\rm ice}=150$, 50, and 15~m cases are baroclinic-eddy-dominated, and the 1.5~m case is slantwise-convection-dominated (Fig.~\ref{fig:sens_Bbot} and Fig.~\ref{fig:moon_Hice}).

\begin{figure}
    \centering
    \includegraphics[width=0.9\linewidth]{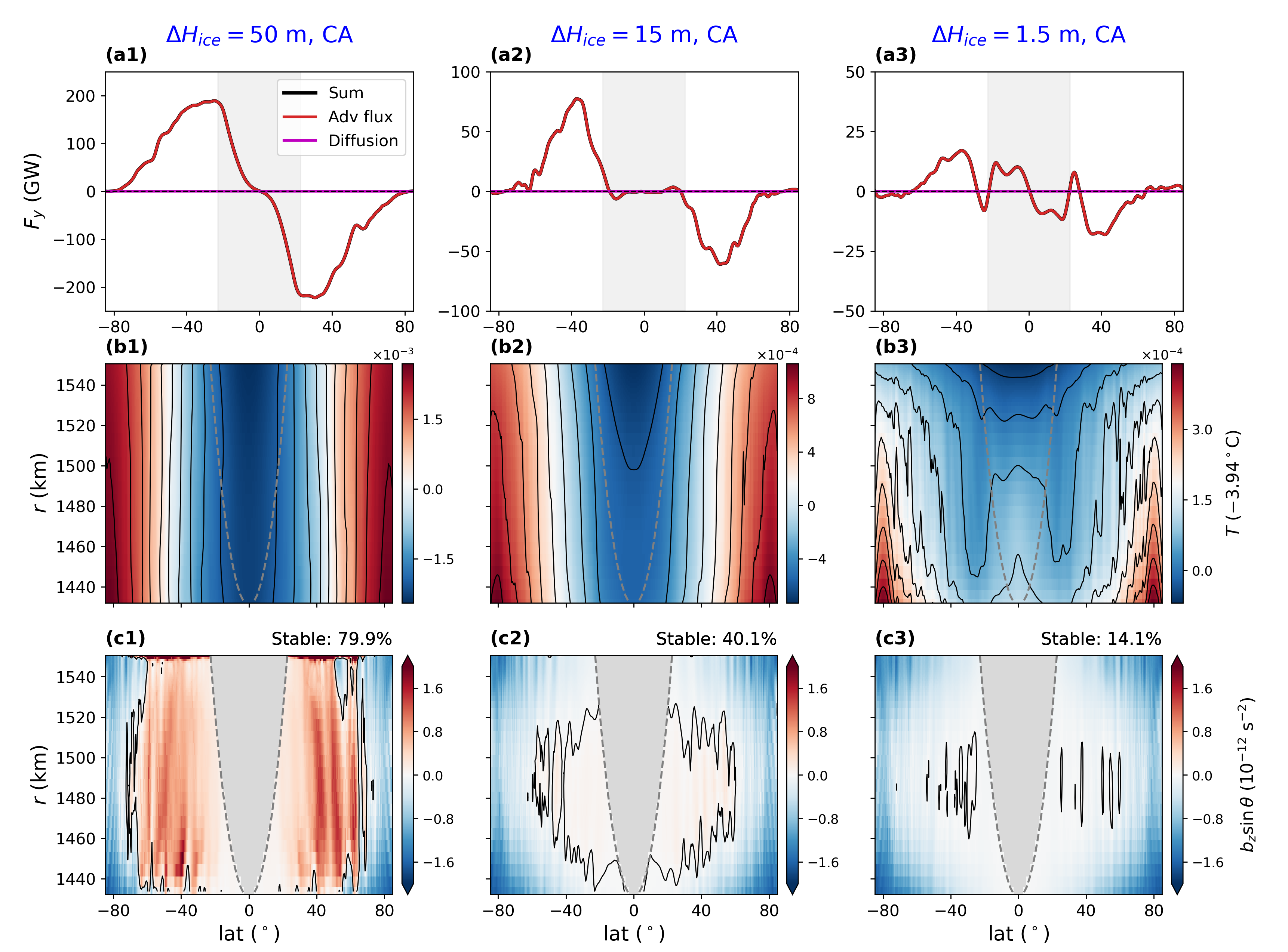}
    \caption{\textbf{Sensitivity test with a different convection scheme.} The same as Fig.~\ref{fig:europa_simulation}, but with the ``convective adjustment'' (CA) scheme, and a coarser resolution of $0.5^\circ$ in the horizontal direction. Here, we combine the heat transport by the mean circulation and resolved eddies into the total advective contribution.}
    \label{fig:sens_CA}
\end{figure}

\subsection{Sensitivity tests on convective scheme}\label{app:sens_conv}

To test the sensitivity of our results to the convection parameterization, we repeat simulations using the traditional ``convective adjustment scheme'' in MITgcm \citep{adcroft2018mitgcm}. This scheme increases the vertical diffusivity $\kappa_r$ wherever $N^2<0$, and we set the enhanced diffusivity to 13.8~m$^2$~s$^{-1}$ (compared with the background value of $\kappa_r=5 \times 10^{-4}$~m$^2$~s$^{-1}$), representative of the effective diffusivity associated with slantwise convection. Although this scheme does not capture the poleward heat transport associated with slantwise convection \citep{zeng2026parameterizing}, it has been used in previous icy moon ocean studies \citep[e.g.,][]{kang2022does,kang2023modulation,zeng2024effect} and therefore provides a useful comparison. To reduce computational cost, we adopt a coarser horizontal resolution of $0.5^\circ$. We test three cases near the transition: $\Delta H_{\rm ice}=50$, 15, and 1.5~m. The stratification-based regime classifications remain consistent with those obtained using the slantwise convection scheme (Fig.~\ref{fig:sens_CA} and Fig.~\ref{fig:moon_Hice}): the 50~m case is baroclinic-eddy-dominated, and the 15~m and 1.5~m cases are slantwise-convection-dominated. This is consistent with our theoretical scaling, which is derived from baroclinic-eddy theory and does not depend on how convection is represented.

The meridional heat transport is sensitive to the convection scheme, particularly as convection becomes more important. For $\Delta H_{\rm ice}=50$~m, the magnitude and direction of heat transport remain similar between the two schemes, because most of the ocean is stably stratified. Convective adjustment is only activated near the poles, where the rotational axis and gravitational direction converge, so that the two schemes have similar effects \citep{zeng2026slantwise}. For $\Delta H_{\rm ice}=15$ and 1.5~m, convection becomes increasingly important at lower latitudes. Because traditional convective adjustment does not represent poleward heat transport by slantwise convection, meridional heat transport remains equatorward. This is consistent with \cite{zeng2026parameterizing}, which also found that traditional convective adjustment substantially underestimates and reverses the direction of meridional heat transport by slantwise convection. These results suggest that the qualitative regime transition is relatively insensitive to the convection scheme, while accurate predictions of meridional heat transport in the convection-dominated regime require an appropriate representation of slantwise convection.

\section{Simulation diagnostics}

\subsection{Decomposition of the meridional heat transport}\label{app:Qydecomp}

By integrating the advective and diffusive temperature fluxes \citep{vallis2017atmospheric} in the zonal and vertical directions, the total meridional heat transport can be expressed as

\begin{equation}\label{eq:heatflux}
    F_y = \rho_w c_{pw} \int_{0}^{2\pi} \int_{r_{bot}}^{r_{surf}} \overline{vT} \ r \cos{\theta} dr d\lambda - \rho_w c_{pw} \int_{0}^{2\pi} \int_{r_{bot}}^{r_{surf}} \boldsymbol{e_y} \cdot (\overline{\boldsymbol{\kappa} \nabla T}) r \cos{\theta} dr d\lambda,
\end{equation}

\noindent where $\lambda$ is longitude, $v$ is the meridional velocity, $\boldsymbol{\kappa}=\boldsymbol{\kappa}_b+\boldsymbol{\kappa}_{SL}$ is the total diffusivity tensor, consisting of the background diffusivity ($\boldsymbol{\kappa}_b$) and the parameterized diffusivity due to slantwise convection ($\boldsymbol{\kappa}_{SL}$). The advection term can be decomposed as $\overline{vT}=\overline{v}\overline{T}+\overline{v'T'}$, where the overline denotes a time and zonal average, and primes denote deviations from this average. Equation~\ref{eq:heatflux} can then be written as

\begin{equation}\label{eq:heatflux_components}
\begin{aligned}
    F_y &= 2\pi \rho_w c_{pw} \int_{r_{bot}}^{r_{surf}} \overline{v}\overline{T} \ r \cos{\theta} dr \\
    & + 2\pi \rho_w c_{pw} \int_{r_{bot}}^{r_{surf}} \overline{v'T'} \ r \cos{\theta} dr \\
    & - 2\pi\rho_w c_{pw} \int_{r_{bot}}^{r_{surf}} \boldsymbol{e_y} \cdot (\overline{\boldsymbol{\kappa}_{SL} \nabla T}) r \cos{\theta} dr \\
    & - 2\pi\rho_w c_{pw} \int_{r_{bot}}^{r_{surf}} \kappa_{h} \frac{\partial \overline{T}}{\partial \theta} \cos{\theta} dr,
\end{aligned}
\end{equation}

\noindent where $\kappa_h$ is the prescribed, constant background horizontal diffusivity. The four terms on the right-hand side represent contributions from the mean circulation, resolved eddies, parameterized slantwise convection, and background horizontal diffusion, respectively. The resolved eddy contribution may include resolved convection and therefore cannot be attributed entirely to baroclinic eddies in regions with unstable stratification. In Fig.~\ref{fig:europa_simulation}a, the mean-circulation and background-diffusion contributions are combined. In Fig.~\ref{fig:sens_Bbot}a and Fig.~\ref{fig:sens_CA}a, we combine the mean-circulation and resolved-eddy contributions into a single advective heat transport term because their separate contributions exhibit substantial spatial noise.

\subsection{Thermal wind balance}\label{app:thermal-wind}

\begin{figure}
    \centering
    \includegraphics[width=1.0\linewidth]{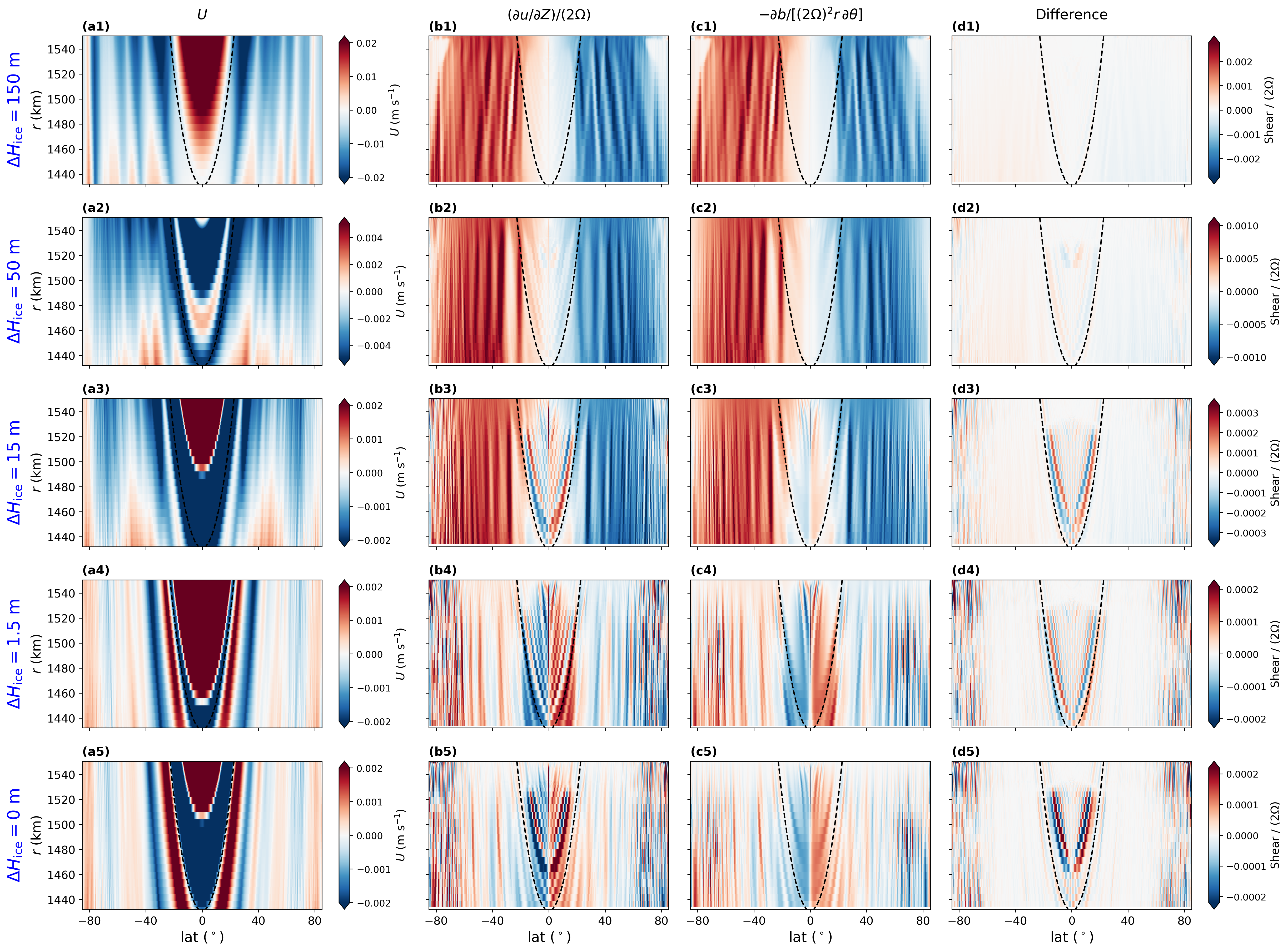}
    \caption{\textbf{Thermal wind balance in the simulations.} From top to bottom, the rows correspond to simulations with $\Delta H_{\rm ice}=150$, 50, 15, 1.5, and 0~m, respectively. The first column shows the zonal-mean zonal velocity $u$. The color scale is saturated outside the tangent cylinder to better illustrate the mid-latitude jets. The second column shows the diagnosed shear along the rotational axis, $\partial u/\partial z$. The third column shows the thermal wind prediction, $-(1/2\Omega r)(\partial b/\partial \theta)$. The fourth column shows the diagnosed shear minus the predicted shear. All shear values are normalized by $2\Omega$ to represent shear-based Rossby numbers. Black dashed lines indicate the tangent cylinder.}
    \label{fig:thermal-wind}
\end{figure}

Here, we examine the thermal wind balance in the simulations. In rapidly rotating deep oceans, the thermal wind relation is \citep[cf.][]{zeng2025symmetric}

\begin{equation}
    2\Omega \frac{\partial u}{\partial z} = - \frac{1}{r} \frac{\partial b}{\partial \theta},
\end{equation}

\noindent where $\partial / \partial z$ denotes the axial derivative along the rotation axis. Figure~\ref{fig:thermal-wind} compares the diagnosed axial shear with the shear predicted by this relation. In the $\Delta H_{\rm ice}=150$~m simulation and the stably stratified mid-latitude interior of the $\Delta H_{\rm ice}=50$~m and 15~m simulations, where baroclinic eddies dominate, the axial shear closely follows the thermal wind prediction. In the $\Delta H_{\rm ice}=1.5$~m and 0~m simulations, the shear is much weaker and shows more pronounced small-scale variations, with larger relative departures from thermal wind balance. This is expected, because thermal wind requires hydrostatic balance to hold \citep[cf.][]{zeng2025symmetric}.

\section{Comparison with \cite{kvorka2024role}}\label{app:kvorka}

\cite{kvorka2024role} performed coupled ice-ocean simulations over a range of nondimensional parameters. To compare their results with our transition criterion, we convert their nondimensional simulation parameters into effective dimensional quantities.

For $\Delta H_{\rm ice}$, we use the maximum ice shell thickness contrast in each simulation as a representative measure. For $\Delta H_{\mathrm{ice},c}$ (Equation~\ref{eq:HiceScale_buoyancy}), we adopt $\Omega=4.6\times10^{-6}$~s$^{-1}$, $R=2575$~km, and $D=500$~km from their Table~1. Two additional quantities need to be determined: the bottom buoyancy flux, $B_{\rm bot}$, and the buoyancy contrast per unit ice shell thickness contrast, $k_b \equiv k_p \rho_i \alpha_T g^2$. For simplicity, we neglect the depth dependence of gravity and the area of spherical surfaces, which affect the estimated $\Delta H_{\mathrm{ice},c}$ by less than a factor of two.

The Ekman, Rayleigh, and Prandtl numbers are defined as

\begin{equation}\label{eq:non-dim}
    \Ek = \frac{\nu}{\Omega D^2}, \ \Ra = \frac{\Delta b_v D^3}{\nu \kappa}, \ \Pr=\frac{\nu}{\kappa},
\end{equation}

\noindent where $\Delta b_v$ is the mean vertical buoyancy contrast. These definitions give

\begin{equation}\label{eq:dim-para}
    \nu = \Ek \Omega D^2, \ \kappa = \frac{\Ek}{\Pr} \Omega D^2, \ \Delta b_v = \frac{\Ra \Ek^2}{\Pr} \Omega^2 D.
\end{equation}

The Nusselt number describes the ratio of the total to the conductive buoyancy flux. Under the geometric approximation above, we have

\begin{equation}\label{eq:Nu}
    \Nus \approx \frac{B_{\rm bot}}{\kappa \Delta b_v /D}.
\end{equation}

The effective bottom buoyancy flux is therefore

\begin{equation}\label{eq:fac1}
    B_{\rm bot} = \Nus \frac{\kappa \Delta b_v}{D} = \frac{\Nus \Ra \Ek^3}{\Pr^2} \Omega^3 D^2.
\end{equation}


To determine $k_b$, we use the parameter $K$ introduced by \cite{kvorka2024role}, which describes the pressure dependence of the melting temperature (cf. their Equation~39):

\begin{equation}
    K= \frac{\rho_w g |d T_f/d p|}{|\partial T/\partial r|_{\rm top}} \approx \frac{\rho_w \kappa g^2 \alpha_T k_p}{B_{\rm bot}},
\end{equation}

\noindent where we used the boundary condition $\kappa g \alpha_T |\partial T/\partial r|_{\rm top}=B_{\rm top}$, and neglected the area difference so that $B_{\rm top} \approx B_{\rm bot}$. As a result, we have

\begin{equation}\label{eq:fac2}
    k_b \equiv k_p \rho_i \alpha_T g^2 = \frac{\rho_i}{\rho_w} \frac{K B_{\rm bot}}{\kappa}.
\end{equation}

Substituting Equations~\ref{eq:fac1}~\&~\ref{eq:fac2} into Equation~\ref{eq:HiceScale_buoyancy} gives $\Delta H_{\mathrm{ice},c}$ for each simulation with $K>0$.

In our framework, these effective dimensional parameters place the simulations of \cite{kvorka2024role} in the slantwise-convection-dominated regime, in contrast to the baroclinic-eddy-dominated regime expected for Titan. This difference can be understood from two aspects of the effective forcing. First, the effective bottom buoyancy flux inferred from Equation~\ref{eq:fac1} is $1.1\times10^{-8}$--$2.4\times10^{-8}$~m$^2$~s$^{-3}$, much larger than the estimated Titan range of $3.1\times10^{-13}$--$2.9\times10^{-12}$~m$^2$~s$^{-3}$ (Table~\ref{tab:moons}), which favors stronger convection relative to baroclinic eddies. Second, $k_b$ ranges from $5.2\times10^{-11}$ to $2.4\times10^{-9}$~s$^{-2}$ in the simulations, compared with the expected range of $5.5\times10^{-9}$--$5.7\times10^{-8}$~s$^{-2}$ for Titan. This corresponds to a weaker pressure-dependent lateral buoyancy forcing for a given ice shell thickness contrast, reducing the relative importance of baroclinic eddy transport in our scaling. Together, these differences explain why the simulated cases and Titan occupy different heat transport regimes under our transition criterion.

%
%

\section*{Open Research Section}

The processed data supporting this study will be made publicly available on Zenodo upon acceptance of this manuscript (reserved DOI: 10.5281/zenodo.25368138). For access to the original simulation data from \cite{kang2023modulation} and \cite{kvorka2024role}, we refer readers to the respective publications.

\section*{Conflict of Interest declaration}
The authors declare that there are no conflicts of interest for this manuscript.

\acknowledgments
We thank Wanying Kang, Shuang Wang, and Edwin Kite for helpful discussions and comments. We thank Wanying Kang for sharing the simulation output in \cite{kang2023modulation}. This work was completed using resources provided by the University of Chicago Research Computing Center. ChatGPT (OpenAI) and Claude (Anthropic) were used to improve the clarity and grammar of the manuscript. Codex (OpenAI) was used to assist in debugging and refining data analysis scripts. The first author reviewed and tested all AI-assisted modifications.

\bibliography{references}

\end{document}